\documentclass{aastex701}
\usepackage{amsmath,amssymb,booktabs,placeins,xcolor}
\usepackage{tikz}
\usetikzlibrary{arrows.meta}
\graphicspath{{./}}
\journalinfo{\strut}
\usepackage{etoolbox}
\makeatletter
\patchcmd{\frontmatter@title@above}
  {Typeset using \LaTeX\ {\bf default} style in AASTeX7.0.1}
  {arXiv preprint}
  {}{\PackageError{manuscript}{Preprint header could not be set}{Check the AASTeX version.}}
\makeatother
\shorttitle{Inclination information and orientation reconstruction}
\shortauthors{Guo et al.}

\begin{document}

% ===== sections/frontmatter =====
\title{Inclination Information and Orientation Reconstruction for Gaia Astrometric Binaries}

\author[0009-0009-3434-4796]{Yiyang Guo}
\email{yiyangguo@sjtu.edu.cn}
\affiliation{Department of Astronomy, School of Physics and Astronomy and Shanghai Key Laboratory for Particle Physics and Cosmology,
Shanghai Jiao Tong University, Shanghai 200240, People's Republic of China}

\author[0000-0001-6039-0555]{Fabo Feng}
\email{ffeng@sjtu.edu.cn}
\affiliation{Department of Astronomy, School of Physics and Astronomy and Shanghai Key Laboratory for Particle Physics and Cosmology,
Shanghai Jiao Tong University, Shanghai 200240, People's Republic of China}
\affiliation{State Key Laboratory of Dark Matter Physics, Tsung-Dao Lee Institute \& School of Physics and Astronomy,
Shanghai Jiao Tong University, Shanghai 201210, China}

\author{Xiaohu Yang}
\email{xhyang@sjtu.edu.cn}
\affiliation{Department of Astronomy, School of Physics and Astronomy and Shanghai Key Laboratory for Particle Physics and Cosmology,
Shanghai Jiao Tong University, Shanghai 200240, People's Republic of China}
\affiliation{State Key Laboratory of Dark Matter Physics, Tsung-Dao Lee Institute \& School of Physics and Astronomy,
Shanghai Jiao Tong University, Shanghai 201210, China}

\correspondingauthor{Fabo Feng}

\begin{abstract}
Orbital inclination is needed to infer companion masses from radial
velocities. Near face-on, measurement noise can mimic the small change
in projected shape caused by a tilt, contributing to the apparent deficit
of nearly face-on binaries in Gaia Data Release 3 (DR3).
Using the Thiele--Innes coefficients and their covariance from the
Gaia DR3 non-single-star catalogue, we examine how their uncertainties
propagate into orbital size and inclination for a nearly face-on
catalogue solution. We reconstruct each source's orbital orientation
on a unit sphere, using a representation analogous to the
unit orbital angular-momentum vector. We compare these reconstructions
with Monte Carlo (MC) propagation of the coefficient uncertainties.

In a controlled mock at an injected amplitude signal-to-noise ratio
of 7.74, the stacked weight within $20^\circ$ of either face-on pole
is 0.60\% with MC and 7.43\% with our reconstruction, compared with
an injected fraction of 7.28\%. For the 132,759 Gaia DR3 astrometric
orbital solutions, our recommended Smooth-boundary switch uses the
new reconstruction for 36\% of the sources and raises the stacked
weight within $20^\circ$ of either pole from 3.58\% with MC alone
to 7.40\%. This approach mitigates the apparent face-on deficit in
the DR3 binary sample by retaining near-face-on inclinations that
remain consistent with the measurements of low-signal sources.
\end{abstract}

\keywords{\uat{Astrometric binary stars}{79} --- \uat{Orbit determination}{1175} --- \uat{Orbital elements}{1177} --- \uat{Substellar companion stars}{1648} --- \uat{Gaia}{2360}}
% ===== End sections/frontmatter =====
% ===== sections/section1 =====

\section{Introduction}

The radial-velocity mass function depends on $\sin i$, where the
orbital inclination $i$ is the angle between the orbital angular
momentum and the line of sight.
For a given primary mass, the minimum companion mass is obtained for an
edge-on orbit. A candidate with a brown-dwarf minimum mass can therefore
be a low-mass star on a nearly face-on orbit. Measuring inclinations
helps establish which companions belong in the brown-dwarf mass range
and how rare they are relative to planets and stars
\citep{sahlmann2011search,kiefer2019sophie,cui2026desert}.

The Campbell elements $(a_0,i,\Omega,\omega)$ describe the angular
semimajor axis of the photocentre orbit, its inclination, the longitude
of the ascending node, and the argument of periastron. The
Thiele--Innes coefficients $(A,B,F,G)$, collectively ABFG, describe the same orbit
projected onto the sky. For a given period, eccentricity, and orbital
phase, these four coefficients enter the astrometric model linearly.
Recovering the Campbell elements from them requires a nonlinear
transformation \citep{halbwachs2023gaia}.

The Gaia DR3 non-single-star (NSS) catalogue contains more than
$10^5$ astrometric orbital solutions \citep{halbwachs2023gaia}.
If orbital orientations are isotropic, $\cos i$ is uniformly
distributed. For circular orbits of the same angular semimajor axis,
a simple model with random scan directions predicts a larger
root-mean-square along-scan displacement for face-on orbits than for
edge-on orbits. The published Gaia DR3 \texttt{Orbital} solutions
show a deficit of nearly face-on orbits relative to a detection
benchmark based on this signal dependence \citep{arenou2023gaia}.

Even a detected orbit can have a poorly determined inclination.
\citet{makarov2025orbital} derived a relation between the four
Thiele--Innes coefficients and inclination whose inverse becomes
singular at the face-on poles. He used Monte Carlo propagation to
show how the coefficient errors affect both inclination and orbital
size, and suggested exploring alternative orbit parameterizations
even at the cost of linearity in the astrometric fit. Building on
his analysis of the singularity, we revisit his nearly face-on
source with its full Gaia covariance and test a reconstruction that
assigns weight directly to orbital orientations.

We use U-space to reconstruct a distribution of orbital orientations
for each source. U-space uses a spherical representation
analogous to the unit angular-momentum vector, with $i$ as the polar
angle and $2\Omega$ as the azimuth. Doubling the node angle maps the
two astrometrically equivalent node choices to the same point. At
either face-on pole, all node angles map to a single point.
Section~\ref{sec:inclination_information} explains why a small tilt
is difficult to measure, illustrates covariance propagation for one
source, and relates the catalogue uncertainties to the inclinations
allowed near either pole.
Section~\ref{sec:ch3_methods_mock} describes the controlled mock and
the reconstruction methods. Section~\ref{sec:ch4_mock_results}
compares U-space reconstruction with Monte Carlo propagation of the
ABFG covariance for individual mock sources and for the injected
population. Section~\ref{sec:ch5_gaia} applies both methods to the
Gaia DR3 orbital sample and compares the inclination medians and
stacked distributions. Section~\ref{sec:discussion_conclusions}
discusses the interpretation of the DR3 distributions and prospects
for analyses with Gaia DR4 epoch astrometry.
% ===== End sections/section1 =====

% ===== sections/section2 =====
\section{Nonzero fitted inclinations for nearly face-on orbits}
\label{sec:inclination_information}

\subsection{From the inclination contours to the projected orbit}
\label{subsec:ch2_projection_geometry}

The four Thiele--Innes coefficients $(A,B,F,G)$ map two dimensionless
orbital-plane coordinates to angular offsets on the sky. $A$ and $F$
give the northward components of the two orbital basis vectors, and
$B$ and $G$ their eastward components. Let $a_0$ be the angular
semimajor axis of the photocentre orbit and $i$ the angle between the
orbital angular momentum and the line of sight. With $\Omega$ the
longitude of the ascending node, $\omega$ the argument of periastron,
and $R(\alpha)$ a counterclockwise planar rotation through angle
$\alpha$, the projection is
\begin{equation}
 \begin{pmatrix}A&F\\ B&G\end{pmatrix}
 =a_0 R(\Omega)
 \begin{pmatrix}1&0\\0&\cos i\end{pmatrix} R(\omega).
 \label{eq:ch2_projection_matrix}
\end{equation}
The middle matrix shortens one axis by a factor $|\cos i|$.
Conversely, the two lengths
$r_+=\sqrt{(A+G)^2+(B-F)^2}$ and $r_-=\sqrt{(A-G)^2+(B+F)^2}$
give the semimajor axis and inclination through
\begin{equation}
 a_0=\frac{r_++r_-}{2},\qquad
 \cos i=\frac{r_+-r_-}{r_++r_-}.
 \label{eq:ch2_mc_elements}
\end{equation}

\begin{figure}[!htbp]
 \centering
 \includegraphics[width=0.77\linewidth]{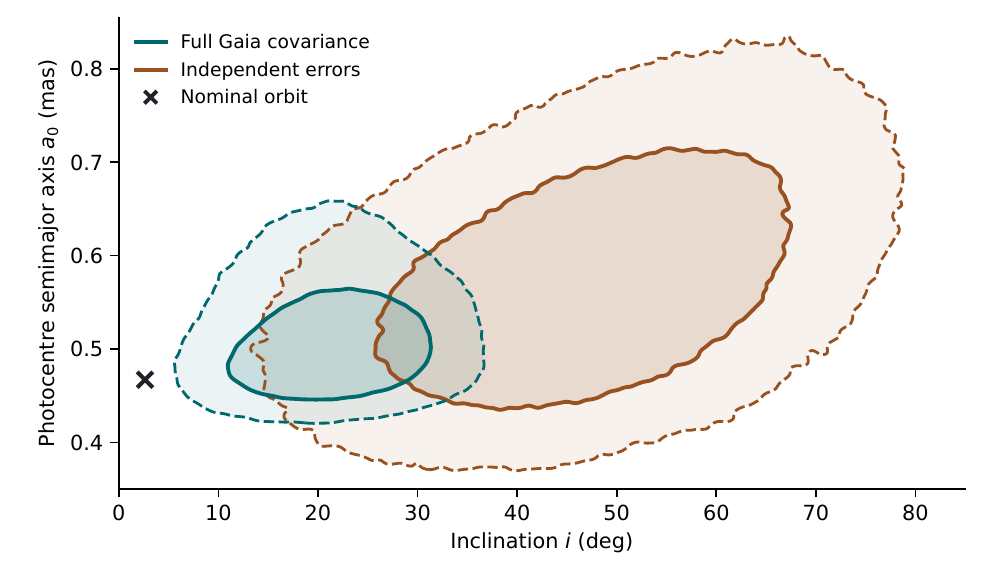}
 \caption{Monte Carlo (MC) propagation of the Thiele--Innes coefficient
 errors for Gaia DR3 1988288559178163840. The cross marks the nominal
 orbit. Each set of contours uses
 $10^6$ equally weighted Gaussian draws centred on the same measured
 $(A,B,F,G)$, with either the full catalogue covariance (teal) or
 only its diagonal entries (brown). Solid and dashed curves enclose
 68\% and 95\% of the draws in the $(i,a_0)$ plane.
 The Spearman rank correlations are 0.11 and 0.41, respectively.}
 \label{fig:ch2_a0_i}
\end{figure}

For Gaia DR3 1988288559178163840, the catalogue coefficients give
$a_0=0.467$ milliarcseconds (mas) and $i=2.63^\circ$.
Yet when \citet{makarov2025orbital}
perturbed the four coefficients independently within their formal errors,
the mean inferred inclination was $47.3^\circ$. Figure~\ref{fig:ch2_a0_i}
shows what happens to the joint distribution of $a_0$ and $i$. With
independent errors the contours slope towards larger $a_0$ at larger
$i$. With the Gaia correlations included, the contours contract, the
inclination median falls from $47.6^\circ$ to $21.5^\circ$, and the
association with $a_0$ becomes weak. In both cases the nominal orbit
lies outside the contour enclosing 95\% of the draws. Few draws
reach inclinations as small as the nominal value because two
combinations of the measured coefficients must both be small compared
with the orbital semimajor axis.

\citet{makarov2025orbital} identified the boundary responsible for
this behaviour. Write $\theta=\min(i,\pi-i)$ for the angular distance
to the nearer face-on pole ($i=0^\circ$ or $180^\circ$). For
$\cos i\ne0$, define the dimensionless combination $w$ by
\begin{equation}
 w=\frac{A^2+B^2+F^2+G^2}{AG-BF}=\cos i+\frac{1}{\cos i},
 \qquad |w|-2=\frac{(1-\cos\theta)^2}{\cos\theta}.
 \label{eq:ch2_makarov_boundary}
\end{equation}
At either pole, $|w|=2$. For $0<\theta<\pi/2$, differentiating
$|w|=\cos\theta+1/\cos\theta$ gives
\[
 \frac{\mathrm{d}\theta}{\mathrm{d}|w|}
 =\frac{\cos^2\theta}{\sin^3\theta}
 \sim \theta^{-3}\qquad(\theta\to0),
\]
with $\theta$ in radians. The inclination inversion is singular at the
poles because this derivative diverges. A small change in the measured
$|w|$ near 2 can then produce an appreciable change in the inferred tilt.

Equation~\eqref{eq:ch2_mc_elements} identifies the coefficient
combinations that must vanish at each pole.
At $i=0^\circ$, $r_-=0$ requires both $A-G=0$ and $B+F=0$.
At $i=180^\circ$, $r_+=0$ requires both $A+G=0$ and $B-F=0$.
With continuous, nondegenerate errors in the two relevant combinations,
the probability of satisfying both equalities exactly is zero.
Fluctuations of either sign give a positive length.

These same lengths explain the contours in Figure~\ref{fig:ch2_a0_i}.
Near $0^\circ$, an increase in $r_-$ at fixed $r_+$ increases both
$i$ and $a_0$. How clearly this trend appears depends on the joint
errors in the two lengths. For this source, retaining the Gaia
correlations reduces the standard deviations of $A-G$ and $B+F$
from 0.213 and 0.104 mas to 0.027 and 0.034 mas, respectively.
The draws then explore much smaller distortions, bringing the teal
contours closer to the pole.

\begin{figure}[!htbp]
 \centering
 \includegraphics[width=0.85\linewidth]{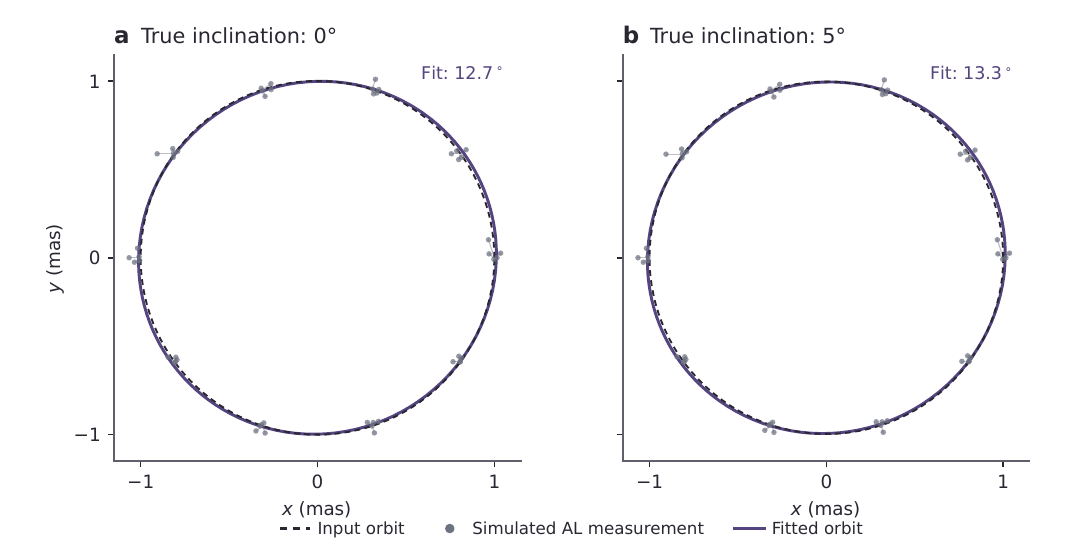}
 \caption{Projection of two intrinsically circular orbits of radius
 1 mas at true inclinations of $0^\circ$ (a) and $5^\circ$ (b).
 The dashed curves are the projected input orbits. The solid curves
 are free Thiele--Innes fits to 50 simulated along-scan measurements
 per orbit. The two examples share the same scan geometry and the same
 realization of independent 0.05 mas Gaussian measurement errors.}
 \label{fig:intro_projection_geometry}
\end{figure}

An intrinsically circular orbit makes the zero condition visible on the
sky. Its projected semimajor axis is $a_0$ and its projected semiminor
axis is $b=a_0\cos\theta$. Their difference, $\Delta a$, is the
smaller of the two lengths above,
\begin{equation}
 \Delta a=a_0-b=\min(r_+,r_-)=a_0(1-\cos\theta)
 \simeq \tfrac12 a_0\theta^2 .
 \label{eq:intro_small_angle_information}
\end{equation}
For a 1 mas circle, a tilt of $5^\circ$ shortens one axis by just
0.0038 mas. Figure~\ref{fig:intro_projection_geometry} adopts an
along-scan uncertainty of 0.05 mas per simulated field-of-view transit.
For comparison, applying the magnitude-dependent Gaia noise model of
\citet{elbadry2024gaiamock} to our DR3 binary sample gives a median
per-transit uncertainty of 0.049 mas. With the same noise
realization, the face-on and $5^\circ$ projections give almost
indistinguishable fitted ellipses. A common shift
of the centre preserves a circle. Errors that perturb the shape,
however, almost surely give unequal fitted axes when the fit is free
to choose an ellipse. A circular model can therefore fit the data well
even when the unrestricted best fit has a nonzero tilt. The circle
illustrates the projection for zero eccentricity. The coefficient
conditions at the poles also apply to eccentric orbits. The teal
95\% contour in Figure~\ref{fig:ch2_a0_i} shows the corresponding
spread for the Gaia source. It includes solutions throughout
$10^\circ\leq i\leq30^\circ$ and, even at $i=20^\circ$, spans
photocentre semimajor axes from about 0.42 to 0.65 mas.

\FloatBarrier

\subsection{Inclination constraints from the catalogue uncertainties}
\label{subsec:ch2_abfg_scope_snr}

The contours give the fraction of draws that occupy a region of the
$(i,a_0)$ plane. Imposing the two equalities for a given pole
directly tests the compatibility of that pole with the measured coefficients.
Let $\hat{\boldsymbol{\beta}}=(\hat A,\hat B,\hat F,\hat G)^{\mathsf T}$
denote the vector of catalogue estimates, with superscript $\mathsf T$
denoting transpose, and let $C_{\rm TI}$ be its published covariance.
For a trial coefficient vector $\boldsymbol{\beta}$, define the squared
distance $d^2$ in units of the coefficient uncertainties by
\begin{equation}
 d^2(\boldsymbol{\beta})=
 (\boldsymbol{\beta}-\hat{\boldsymbol{\beta}})^{\mathsf T}
 C_{\rm TI}^{-1}(\boldsymbol{\beta}-\hat{\boldsymbol{\beta}}).
 \label{eq:ch2_abfg_distance}
\end{equation}
The distances to the exact poles and to the region outside the two
near-face-on caps are, respectively,
\[
 d_{\rm pole}=\min_{\theta=0} d(\boldsymbol{\beta}),\qquad
 d_{\rm face\mbox{-}on}=\min_{\theta\geq20^\circ}d(\boldsymbol{\beta}).
\]
Under Gaussian coefficient errors, $d_{\rm pole}\leq2.448$ means
that at least one exact pole is compatible with the measured
coefficients at the 95\% level. The cutoff follows from the two
linear constraints at each pole. For the source in
Figure~\ref{fig:ch2_a0_i}, $d_{\rm pole}=0.020$. An exactly
face-on orbit is therefore consistent with the catalogue measurements
even though the nominal point lies outside the 95\% covariance MC contour.

The distance $d_{\rm face\mbox{-}on}$ measures how far the
coefficients must move to reach an orbit with $\theta\geq20^\circ$.
If $d_{\rm face\mbox{-}on}>3.080$, every orbit in the four-dimensional
95\% Gaussian confidence ellipsoid lies within $20^\circ$ of a pole.

Of the 5,665 Gaia DR3 \texttt{Orbital} sources with nominal
$\theta<20^\circ$, only 85 meet this confinement criterion.
For most nominally near-face-on systems the catalogue consequently
leaves a range of tilts open. In the next section we use orbits
of known inclination to study how that uncertainty propagates into
individual inclination estimates and their population distribution.
\FloatBarrier

% ===== sections/section3 =====
\section{Controlled mocks and inclination reconstruction in U-space}
\label{sec:ch3_methods_mock}
Both reconstructions use the published ABFG coefficients and their
marginal $4\times4$ covariance matrix for each Gaia DR3 source.
Epoch astrometry is unavailable for refitting these sources.

To compare the two methods, we construct a controlled mock sample with
known inclinations. We compute ABFG from the injected orbits and treat
the remaining eight parameters as known: the orbital period,
eccentricity, phase, and the five basic astrometric parameters (two sky
position coordinates, two proper-motion components, and parallax). We use
the scan times and directions from the Gaia Observation Forecast Tool
(GOST) to calculate the covariance for a fit in which only ABFG are
free, then draw noisy coefficients directly
in ABFG space. Under the linear Gaussian model, this gives the same
sampling distribution as adding noise to the simulated epoch
measurements and refitting only ABFG. Both methods receive the same
mock coefficients and covariances, and we assess their performance
against the injected inclinations.

\subsection{Controlled GOST mock}
\label{subsec:ch3_mock_construction}

We use scan times and directions from GOST\footnote{\url{https://gaia.esac.esa.int/gost/}}
and draw the orbital period, eccentricity, and phase from
simple distributions. Within each mock environment, we hold these
three quantities and the five basic astrometric parameters fixed to
isolate the effect of ABFG measurement errors on inclination recovery.
For the injected orientations we start from an isotropic distribution,
uniform in $u=|\cos i|$, and weight it by the root-mean-square
along-scan displacement for a circular orbit. The resulting density
$p_{\rm inj}(u)\propto\sqrt{1+u^2}$ on $[0,1]$ favours near-face-on
orbits under this idealised sensitivity model \citep{arenou2023gaia}.
Appendix~\ref{app:ch3_mock_sampling} describes the scan selection,
parameter distributions, and injected signals.

We assume independent, zero-mean Gaussian along-scan (AL) errors with a
standard deviation of $\sigma_{\rm AL}=1\,\mathrm{mas}$ per scan.
For scan $j$, the fixed position, proper motion, and parallax give a
known contribution $m_{{\rm ast},j}$, which we subtract from the observed
along-scan coordinate $m_{{\rm obs},j}$. At time $t_j$ the eccentric
anomaly $E_j$ satisfies $E_j-e\sin E_j=2\pi(t_j-T_0)/P$, where
$e$, $P$, and $T_0$ are the fixed eccentricity, period, and epoch of
periastron passage. The orbital-plane coordinates are
$X_j=\cos E_j-e$ and $Y_j=\sqrt{1-e^2}\sin E_j$. For scan angle
$\psi_j$ measured from north towards east, the along-scan model is
\begin{equation}
  m_{{\rm obs},j}-m_{{\rm ast},j}
  =(X_j\cos\psi_j)A+(X_j\sin\psi_j)B
   +(Y_j\cos\psi_j)F+(Y_j\sin\psi_j)G+\epsilon_j,
\end{equation}
where $\epsilon_j$ is the error in scan $j$. The four factors in
parentheses are known and independent of the ABFG values being fitted.
Each scan thus provides one linear constraint on the four coefficients.
In the design matrix $D$, the row for scan $j$ contains the four
coefficients multiplying $A$, $B$, $F$, and $G$, respectively,
\begin{equation}
  D_{j,:}=
  \bigl(X_j\cos\psi_j,\ X_j\sin\psi_j,\
        Y_j\cos\psi_j,\ Y_j\sin\psi_j\bigr).
  \label{eq:ch3_gost_covariance}
\end{equation}
When $D$ has full column rank, weighted least squares determines the
four coefficients. With scan-noise covariance
$N_{\rm AL}=\sigma_{\rm AL}^2 I$, where $I$ is the identity matrix over
the retained scans, the covariance of the four fitted coefficients is
\begin{equation}
  C_{{\rm TI},{\rm fix}}
  =\left(D^{\mathsf T}N_{\rm AL}^{-1}D\right)^{-1}.
  \label{eq:ch2_ti_linear_response}
\end{equation}
In $C_{{\rm TI},{\rm fix}}$, TI denotes Thiele--Innes and the subscript
$\mathrm{fix}$ indicates that the eight remaining parameters are fixed.
Each scan constrains a combination of ABFG, so independent scan
errors can still produce unequal uncertainties and correlated errors
among the fitted coefficients.

We compute the true ABFG vector $\boldsymbol{\beta}_{\rm inj}$ from
the injected orbit using Equation~\eqref{eq:ch2_projection_matrix}.
We denote the measured vector by $\boldsymbol{\beta}_{\rm obs}$ and
generate it directly in coefficient space,
\begin{equation}
  \boldsymbol{\beta}_{\rm obs}
  =\boldsymbol{\beta}_{\rm inj}+\boldsymbol{\eta},
  \qquad
  \boldsymbol{\eta}\sim
  \mathcal N_4\!\left(\boldsymbol{0},C_{{\rm TI},{\rm fix}}\right).
  \label{eq:ch3_mock_measurement}
\end{equation}
Here $\boldsymbol\eta$ is the ABFG measurement error, and
$\mathcal N_4(\boldsymbol 0,C_{{\rm TI},{\rm fix}})$ is the
four-dimensional Gaussian with zero mean and the covariance above. Under the
linear Gaussian model, this produces the same sampling
distribution for ABFG as adding noise to the individual along-scan
measurements and refitting only ABFG while holding the other eight
parameters fixed.

We generate $10^6$ noisy ABFG measurements across 5,000 GOST
environments. The mock is designed to resemble the ABFG inputs from
the Gaia DR3 non-single-star (NSS) catalogue, with four measured
coefficients and a $4\times4$ covariance that reflects the effects of
the scan geometry. Both reconstruction methods receive the same mock
inputs, and we use the injected inclinations to assess their recovery.

\subsection{Representing orbital orientations on the U sphere}
\label{subsec:ch3_u_geometry}

We use a unit sphere to represent orbital orientations. The
inclination $i$ is the polar angle measured from the $i=0^\circ$
pole, and the node angle $\Omega$ gives the direction of the line of
nodes on the sky. Near the same pole, even orbits with very
different node angles have planes that are nearly parallel to the
sky plane. These orientations lie close to one another on the
U sphere.

Adding $180^\circ$ to both $\Omega$ and the argument of periastron
$\omega$ leaves the sky projection unchanged. We therefore take
$\Omega$ modulo $\pi$ and use $\phi=2\Omega$ as the azimuth. With
$i$ as the polar angle, each orientation is represented by
\begin{equation}
  \mathbf U(i,\phi)
  =\bigl(\sin i\cos\phi,\ \sin i\sin\phi,\ \cos i\bigr).
  \label{eq:ch3_u_coordinates}
\end{equation}
This representation has the same spherical form as the unit
angular-momentum vector, with the doubled azimuth mapping
$\Omega$ and $\Omega+\pi$ to the same point. At $i=0^\circ$ or
$180^\circ$, the orbital plane is parallel to the sky plane and
has no unique line of nodes. Since $\sin i=0$, all azimuths map
to the corresponding pole of the U sphere.

\subsection{Fitting and scoring an orbit at a fixed orientation}
\label{subsec:ch3_profile_reconstruction}

For one source, the inputs are the measured Thiele--Innes vector
$\boldsymbol\beta_{\rm obs}=(A_{\rm obs},B_{\rm obs},F_{\rm obs},
G_{\rm obs})^{\mathsf T}$ and its full $4\times4$ covariance $C$.
For a mock measurement, $C=C_{{\rm TI},{\rm fix}}$ from
Equation~\eqref{eq:ch2_ti_linear_response}. For a Gaia source,
$\boldsymbol\beta_{\rm obs}=\hat{\boldsymbol{\beta}}$ and
$C=C_{\rm TI}$ as defined in Section~\ref{subsec:ch2_abfg_scope_snr}.
A trial direction $(i,\phi)$ on the U sphere fixes $i$ and
$\Omega=\phi/2$. We vary the angular semimajor axis of the
photocentre orbit $a_0$ and the argument of periastron $\omega$
to bring the predicted vector $\boldsymbol\beta=(A,B,F,G)^{\mathsf T}$
as close as possible to $\boldsymbol\beta_{\rm obs}$. Using the
ABFG distance in Equation~\eqref{eq:ch2_abfg_distance}, the
minimum squared distance at this direction is
\begin{equation}
  d_{\rm prof}^{\,2}(i,\phi)
  =\min_{a_0\geq0,\,\omega}
   (\boldsymbol\beta-\boldsymbol\beta_{\rm obs})^{\mathsf T}
   C^{-1}
   (\boldsymbol\beta-\boldsymbol\beta_{\rm obs}).
  \label{eq:ch3_joint_profile}
\end{equation}
At fixed $i$ and $\Omega$, the predicted ABFG are linear in
$a_0\cos\omega$ and $a_0\sin\omega$. We solve for both components
in a single weighted least-squares fit. We denote the resulting
best-fit coefficients by $\boldsymbol\beta^\star(i,\phi)$.
Appendix~\ref{subsec:app_u_profile} gives the linear system.

A smaller minimum distance means that the direction admits an
orbit that better matches the measured ABFG. We use the best fit
at each direction to define the profile likelihood. Giving equal
areas of the U sphere equal reference weight, we normalize this
likelihood $L(i,\phi)$ to obtain a density $\rho_U(i,\phi)$ per
unit solid angle $\sin i\,\mathrm{d}i\,\mathrm{d}\phi$,
\begin{equation}
  L(i,\phi)=\exp\!\left[-\frac{d_{\rm prof}^{\,2}(i,\phi)}{2}\right],
  \qquad \rho_U(i,\phi)\propto L(i,\phi).
  \label{eq:ch3_profile_density}
\end{equation}

\subsection{Direction sampling and covariance Monte Carlo}
\label{subsec:ch3_sampling_mc}

We draw directions on the U sphere from a mixture of two
proposals. Each draw is uniform in solid angle with probability
$25\%$ and comes from a local proposal with probability $75\%$.
The local proposal places more draws near the orientation
suggested by the measured ABFG. When it is unavailable, we use
uniform draws throughout. Appendix~\ref{subsec:app_u_proposal}
describes how we construct the local proposal and compute its
density on the sphere.

For draw $k$ at direction $(i_k,\phi_k)$, we set
$\Omega_k=\phi_k/2$ and obtain the best-fit ABFG
$\boldsymbol\beta_k^\star$ and the corresponding distance
$d_k=d_{\rm prof}(i_k,\phi_k)$ as in
Section~\ref{subsec:ch3_profile_reconstruction}. Let
$L_k=L(i_k,\phi_k)=\exp(-d_k^2/2)$ be the profile likelihood
and let $q_k=q_{\rm mix}(i_k,\phi_k)$ be the full mixture
density per unit solid angle at that direction. To correct
for uneven sampling, we assign the normalized weight
\begin{equation}
  w_k=\frac{L_k/q_k}{\sum_j L_j/q_j},
  \label{eq:ch3_importance_weights}
\end{equation}
where the sum runs over all draws for this source, indexed here by $j$. We use the full
mixture density for draws from either component. We monitor
the effective sample size and the sampling error of the
weight in the near-face-on region. For mock measurements
with insufficient numerical precision, we increase the
number of draws (Appendix~\ref{subsec:app_u_precision}).

For comparison, covariance Monte Carlo (MC) draws ABFG vectors
from a four-dimensional Gaussian centred on the measured vector
$\boldsymbol\beta_{\rm obs}$ with covariance $C$,
\begin{equation}
  \boldsymbol\beta_k^{\rm MC}
  \sim \mathcal N_4(\boldsymbol\beta_{\rm obs},C).
  \label{eq:ch3_covariance_mc}
\end{equation}
We convert each ABFG draw to an inclination $i_k$ using
Equation~\eqref{eq:ch3_mc_inclination} and assign equal weights
that sum to one. For each mock measurement, MC uses the same
final number of draws as the U-space reconstruction.

For both methods, we use the folded inclinations $\theta_k$
from Section~\ref{subsec:ch2_projection_geometry} to summarize
the draws. For each measurement, we record the weighted median of
$\theta_k$ and the total weight $W_F=\sum_{\theta_k<20^\circ}w_k$
within $20^\circ$ of a pole.
In Section~\ref{sec:ch4_mock_results}, we compare the individual
medians with the injected folded inclinations and test how
well the stacked distributions recover the injected population.
Each measurement contributes equal total weight to the stack.

\begin{figure}[!htb]
  \centering
\begin{tikzpicture}[
  object/.style={draw, fill=white, line width=.7pt,
                 minimum height=9.5mm, minimum width=30mm, inner sep=3pt,
                 font=\large},
  flow/.style={-{Stealth[length=5.5pt,width=4.4pt]}, line width=.7pt},
  note/.style={font=\small, align=center, inner sep=2pt}
]
  \node[object] (abfg) at (0,0) {$A, B, F, G$};
  \node[object] (elements) at (12,0) {$a_0, i, \Omega, \omega$};
  \node[object, minimum width=23mm] (u) at (6,-2.10) {Uspace};

  \draw[flow] (abfg.east) --
    node[midway,above=2pt] {Covariance MC}
    node[midway,below=3pt,note] {Inclination inversion at the poles (Sect.~\ref{subsec:ch2_projection_geometry})}
    (elements.west);

  \draw[flow] (u.west) --
    node[midway,above=2pt,note] {Fit to measured $A,B,F,G$}
    (abfg.south |- u.west) -- (abfg.south);
  \draw[flow] (u.east) --
    node[midway,above=2pt,note] {Nonsingular linear fit}
    (elements.south |- u.east) -- (elements.south);

  \node[note,anchor=north] at ([yshift=-4pt]u.south)
    {Importance sampling of orientations $(i,2\Omega)$\\[2pt]
     Joint optimization of $a_0$ and $\omega$ at fixed $i,\Omega$};
\end{tikzpicture}
  \caption{Covariance MC and U-space reconstruction of orbital
  orientation. The upper path converts sampled coefficients to
  orbital elements. On the lower path, the linear fit of
  $a_0\cos\omega$ and $a_0\sin\omega$ remains well defined for each
  choice of orientation. At either pole, the data constrain only a
  combination of $\Omega$ and $\omega$.}
  \label{fig:ch3_mc_uspace}
\end{figure}
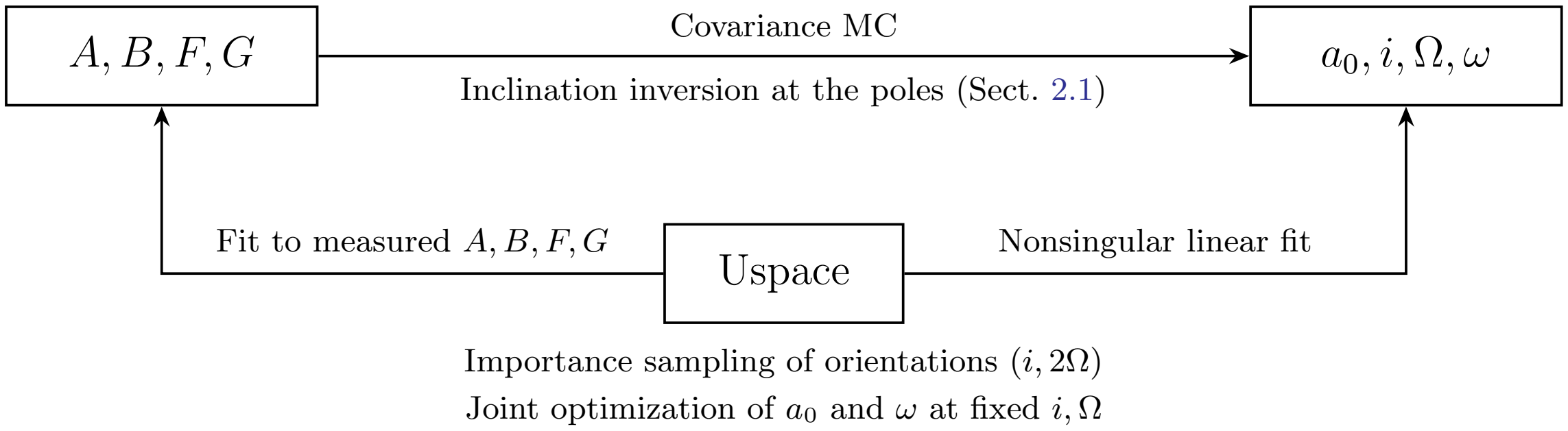

Figure~\ref{fig:ch3_mc_uspace} compares the two sampling procedures.
Covariance MC draws ABFG from the catalogue error distribution and
converts each draw to an inclination. U-space samples candidate
orientations and fits $a_0$ and $\omega$ at each orientation to the
same measured coefficients. The uniform component of the proposal
can sample any polar cap of positive angular radius. A sampled direction receives
weight in proportion to its profile likelihood divided by its proposal
density (Equation~\eqref{eq:ch3_importance_weights}), so a source can
retain weight near a pole when those orientations fit the data. The
profile likelihood at the pole itself can also be evaluated directly.

\FloatBarrier

% ===== End sections/section3 =====
% ===== sections/section4 =====
\section{Recovery of individual inclinations and population distributions}
\label{sec:ch4_mock_results}

We use the mock measurements in Section~\ref{subsec:ch3_mock_construction}
to test U-space reconstruction and covariance Monte Carlo (MC).
For each measurement, we compare the median folded inclination
from each method with the injected value. We also stack the
complete inclination distributions, with equal total weight per
measurement, and compare the stacks with the injected distribution.

The measured amplitude signal $S$ and its injected counterpart
$S_{\rm inj}$ use the measured and injected angular semimajor axes
$a_{0,\rm obs}$ and $a_{0,\rm inj}$, respectively. Both are divided
by the same characteristic ABFG error, the root-mean-square of the four
coefficient standard errors divided by $\sqrt{2}$,
\begin{equation}
  S=
  \frac{a_{0,\rm obs}}
       {\sqrt{(\sigma_A^2+\sigma_B^2+\sigma_F^2+\sigma_G^2)/8}},
  \qquad
  S_{\rm inj}=
  \frac{a_{0,\rm inj}}
       {\sqrt{(\sigma_A^2+\sigma_B^2+\sigma_F^2+\sigma_G^2)/8}}.
  \label{eq:ch4_amplitude_signals}
\end{equation}
Here $\sigma_A$, $\sigma_B$, $\sigma_F$, and $\sigma_G$ are the
standard errors of the four ABFG coefficients. Their squares
are the diagonal entries of the ABFG covariance $C$. We obtain
$a_{0,\rm obs}$ from the measured ABFG using
Equation~\eqref{eq:ch2_mc_elements}. The angular semimajor axis
$a_{0,\rm inj}$ is set when generating the mock.

For each injected orbit, we hold the true ABFG vector and its
covariance $C$ fixed. We draw two independent error vectors from
$\mathcal{N}_4(\boldsymbol{0},C)$ and add each to the same true
ABFG vector. Both measurements therefore have the same
$S_{\rm inj}$. The two noise draws can produce different measured
ABFG coefficients and hence different values of $a_{0,\rm obs}$ and
$S$. We use $S_{\rm inj}$ to compare the signal levels set in the
mock and $S$ to apply the same selection to the mock measurements
and Gaia catalogue sources.

\subsection{Single-source recovery and the reconstructed population}
\label{subsec:ch4_individual_population}

\begin{figure}[htbp]
  \centering
  \includegraphics[width=\linewidth]{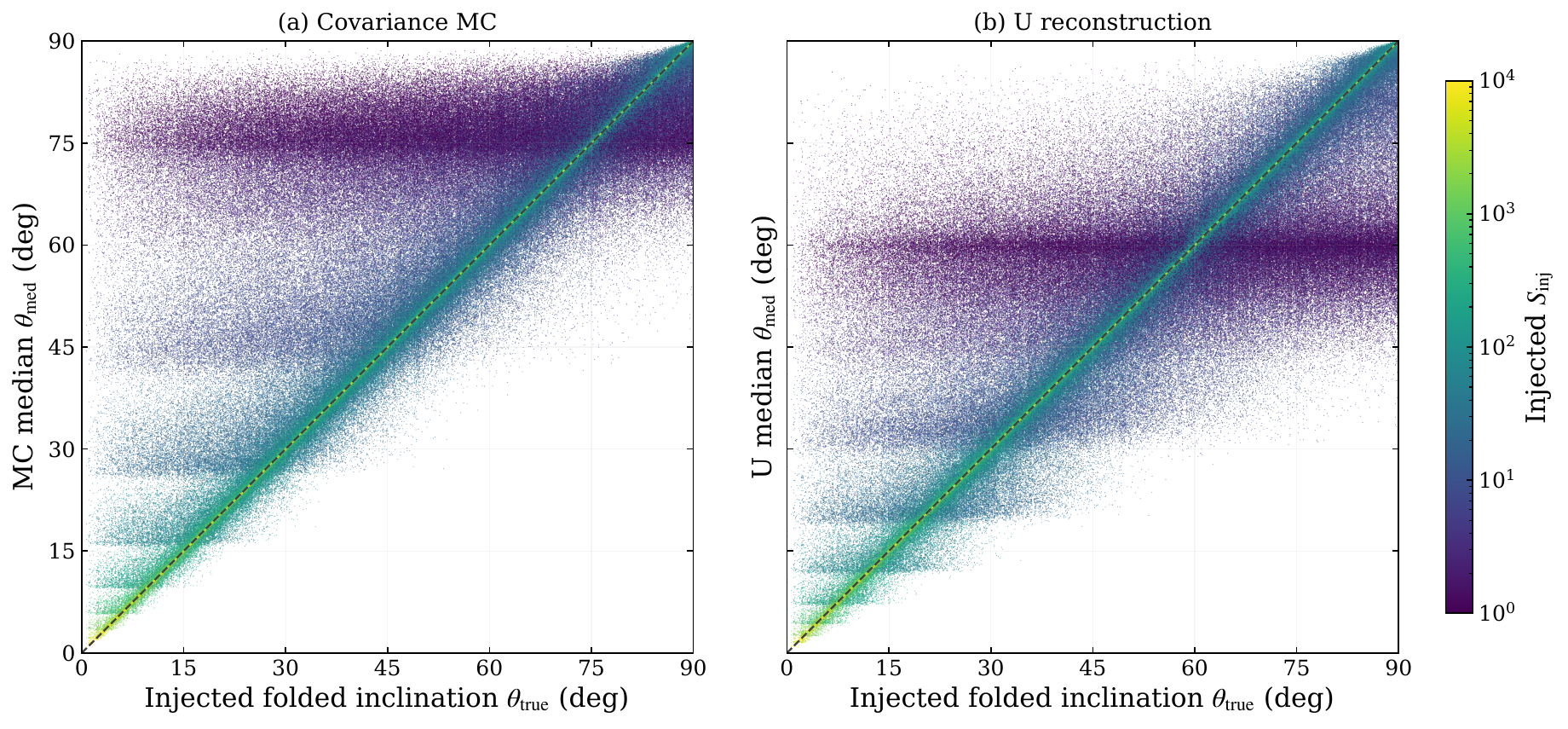}
  \caption{Injected folded inclinations and reconstructed medians for
  covariance MC (left) and U (right). Each panel contains $10^6$ mock
  measurements. Colour indicates the injected amplitude signal $S_{\rm inj}$ on a logarithmic scale,
  and the dashed line indicates exact recovery. For each GOST
  environment and injected orientation, we reuse the same two noise
  realizations across amplitude levels
  (Appendix~\ref{subsec:app_mock_signals}).}
  \label{fig:ch4_truth_medians}
\end{figure}

Let $\theta_{\rm true}$ denote the injected folded inclination
and $\theta_{\rm med}$ the median of the reconstructed distribution
of $\theta$. Figure~\ref{fig:ch4_truth_medians}
compares them for each measurement. At the weakest injected signal,
$S_{\rm inj}=1$, both panels show nearly horizontal bands. Across
the 100,000 measurements at this level, the median of the individual
$\theta_{\rm med}$ values is $59.6^\circ$ for U and $77.0^\circ$
for MC. When the data carry little information about orientation,
U gives nearly equal weight per unit solid angle. In that limit
the folded inclination has density $p(\theta)=\sin\theta$ on
$[0,\pi/2]$ and median $60^\circ$. The U medians therefore tend to
overestimate small tilts and underestimate large ones at weak signal.
At higher signal, both sets of medians approach the diagonal.

At $S_{\rm inj}=7.74$, both methods give
$\theta_{\rm med}\geq20^\circ$ for every measurement. For orbits
injected within $20^\circ$ of a pole, both methods therefore
overestimate the folded inclination. The mean absolute error of the
median for these orbits is $36.64^\circ$ for MC and $25.24^\circ$
for U (Table~\ref{tab:ch4_faceon_precision}). Yet averaging the
regional weight $W_F$ over all measurements gives 0.595\% for MC
and 7.426\% for U, compared with the injected fraction of 7.282\%
(Table~\ref{tab:ch4_population}).

\begin{figure}[htbp]
  \centering
  \includegraphics[width=\linewidth]{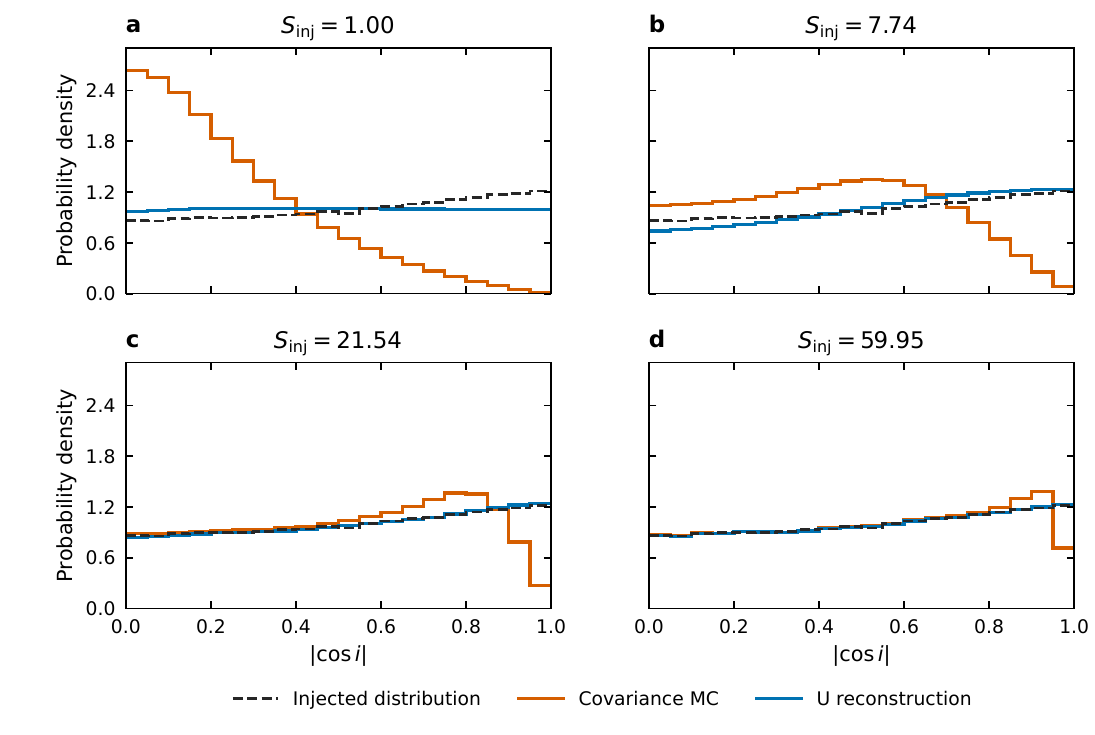}
  \caption{Stacked inclination distributions at four injected signal
  levels. The black dashed line shows the injected distribution,
  and the orange and blue lines show the covariance MC and U stacks.
  Each level uses the same 50,000 injected orientations and two
  noise realizations per orientation. All distributions use 20
  equal-width bins in $u=|\cos i|$ between 0 and 1.
  The face-on region is $u>\cos20^\circ$.
  Appendix~\ref{subsec:app_recovery_bins} describes the binning and
  normalization.}
  \label{fig:ch4_four_signals}
\end{figure}

Figure~\ref{fig:ch4_four_signals} compares the stacks over the
full inclination range. The horizontal coordinate is
$u=|\cos i|=\cos\theta$, so face-on orbits lie near the right
edge. At $S_{\rm inj}=1$, the U stack is nearly uniform in $u$.
A uniform distribution assigns $1-\cos20^\circ\simeq6.03\%$ to
the face-on region, close to the 6.019\% in the U stack.
At this signal level the U stack mostly reflects the equal-area
reference distribution. At $S_{\rm inj}=7.74$, the largest absolute
difference between the reconstructed and injected cumulative
distributions at the plotted bin boundaries is 18.01 percentage
points for MC and 3.19 for U. Both stacks approach the injected
distribution as the signal grows
(Table~\ref{tab:app_cumulative_discrepancies}).

\begin{table}[htbp]
  \centering
  \caption{Face-on fractions recovered from the controlled mock.}
  \label{tab:ch4_population}
  \begin{tabular}{r r r r r}
    \toprule
    $S_{\rm inj}$ &
    \multicolumn{2}{c}{Median fraction (\%)} &
    \multicolumn{2}{c}{Stacked fraction (\%)}\\
    & MC & U & MC & U\\
    \midrule
    1.00   & 0.000 & 0.000 & 0.122 & 6.019\\
    7.74   & 0.000 & 0.000 & 0.595 & 7.426\\
    21.54  & 0.000 & 1.191 & 1.958 & 7.453\\
    59.95  & 4.554 & 7.588 & 4.928 & 7.403\\
    166.81 & 7.029 & 7.311 & 6.995 & 7.307\\
    \bottomrule
  \end{tabular}
  \tablecomments{Median fractions count measurements with
  $\theta_{\rm med}<20^\circ$. Stacked fractions average the weight
  $W_F$ within $20^\circ$ of either pole over all measurements. The injected fraction is 7.282\% at
  every signal.}
\end{table}

We also compare the methods after selecting measurements with
$5\leq S\leq20$, the interval that contains 64.17\% of the
Gaia DR3 sample (Section~\ref{subsec:ch5_selection}). This
selection leaves 25,880 measurements in the held-out mock test set.
The mean absolute errors of the medians are $14.46^\circ$ for
MC and $12.24^\circ$ for U, and U gives the closer median in
60.9\% of the measurements. Relative to the injected inclinations
of these same measurements, the largest cumulative differences
at the equal-width bin boundaries are 20.24 percentage points
for MC and 1.73 for U.

\begin{samepage}
\subsection{Dependence of median accuracy on signal and inclination}
\label{subsec:ch4_mechanism}

The relative median accuracy changes with both injected signal
and true folded inclination. Let $\Delta_{\rm MAE}$ denote the MC
mean absolute error (MAE) minus the U mean absolute error,
\begin{equation}
  \Delta_{\rm MAE}
   =\left\langle|\theta_{\rm med}^{\rm MC}-\theta_{\rm true}|\right\rangle
    -\left\langle|\theta_{\rm med}^{U}-\theta_{\rm true}|\right\rangle,
  \label{eq:ch4_gain}
\end{equation}
where $\theta_{\rm med}^{\rm MC}$ and $\theta_{\rm med}^{U}$ are the
medians for the same mock measurement. The angle brackets denote averages
over measurements local in
$S_{\rm inj}$ and $\theta_{\rm true}$, with the binning and smoothing
described in Appendix~\ref{subsec:app_crossover}. Positive values
indicate smaller median errors for U, and negative values indicate
smaller median errors for MC.
\end{samepage}

\begin{figure}[htbp]
  \centering
  \includegraphics[width=\linewidth]{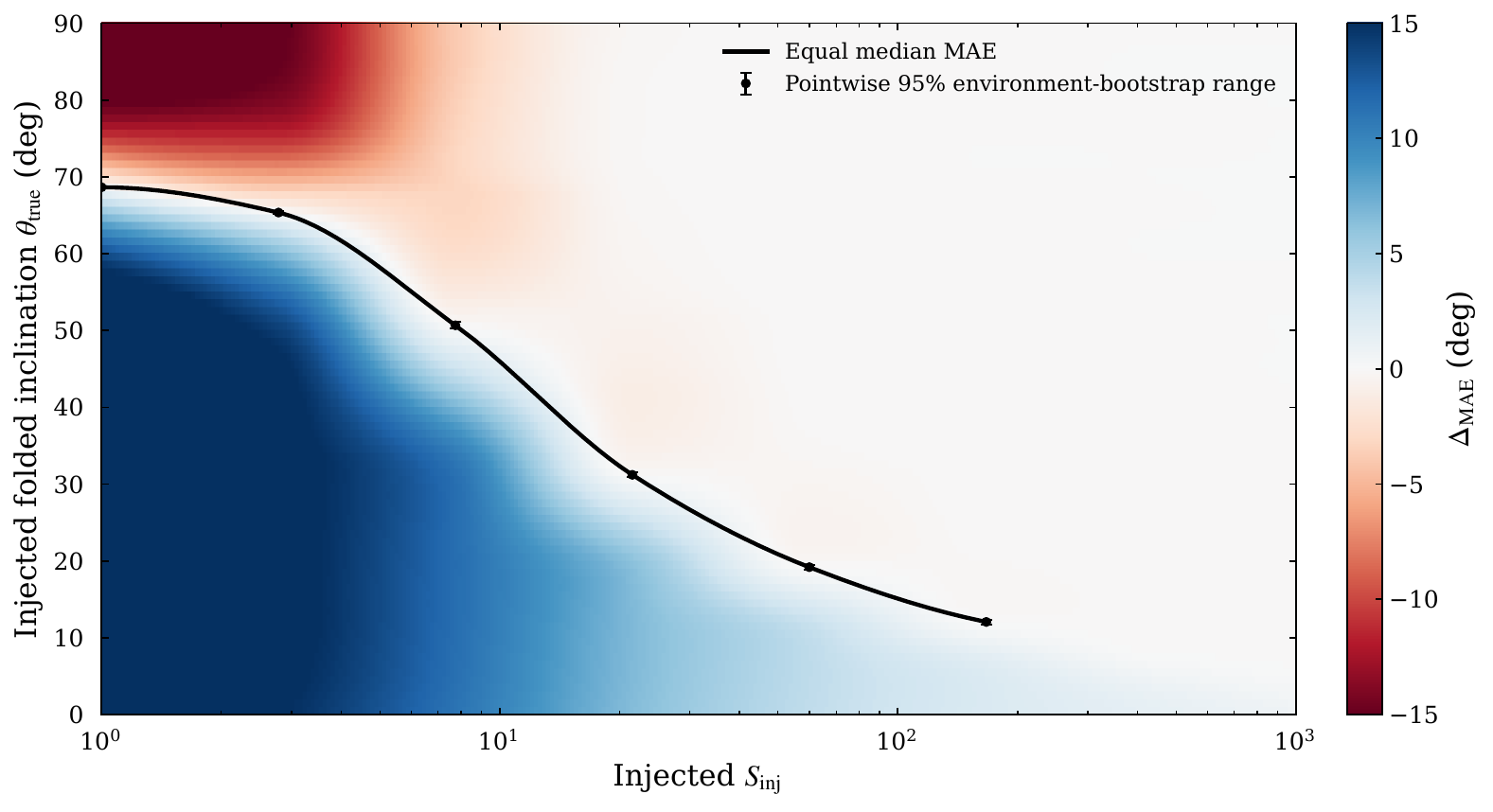}
  \caption{Difference in mean absolute error of the inclination
  medians as a function of injected signal and folded inclination.
  Blue ($\Delta_{\rm MAE}>0$) indicates smaller errors for U and red
  indicates smaller errors for MC. The black curve follows the zero
  crossing over $1\leq S_{\rm inj}\leq166.81$. Points show the
  crossings at the six injected levels in this range, and error bars
  give pointwise 95\% ranges from resampling whole GOST
  environments (Appendix~\ref{subsec:app_crossover}).}
  \label{fig:ch4_mechanism}
\end{figure}
At $S_{\rm inj}=1$, the crossover in
Figure~\ref{fig:ch4_mechanism} is near $69^\circ$. For true folded
inclinations below this angle, the U medians are closer to the
injected values on average. Near the crossover, the two methods
give similar errors, which can be large for both. At
$S_{\rm inj}=166.81$, the crossover moves to about $12^\circ$,
narrowing the range over which U gives smaller errors.

We use the signal dependence of these crossovers to define the
catalogue switching rule in Section~\ref{subsec:ch5_selection}.

% ===== End sections/section4 =====
% ===== sections/section5 =====

\section{Application to the Gaia DR3 orbital sample}
\label{sec:ch5_gaia}

We now apply both methods to the same Gaia DR3 orbital solutions. A local linearisation of the joint astrometric model around each catalogue best fit motivates a four-dimensional Gaussian
approximation in ABFG space. Both methods use the published ABFG covariance to set the scale of the errors and the correlations between coefficients. In the mock, we can compare the reconstructed inclinations with
the injected values. For DR3, we compare the inclinations given
by the two methods and examine how the median histograms differ
from the full distribution stacks.

\subsection{Choosing MC or U using nominal inclination and measured signal}
\label{subsec:ch5_selection}

We use all 132,759 sources with \texttt{Orbital} solutions and valid
Thiele--Innes uncertainties in the Gaia DR3 non-single-star (NSS)
catalogue. Each reconstruction
uses the published ABFG vector and its full, unrescaled marginal
covariance.

We first use the nominal inclination $i_{\rm nom}$, calculated
directly from the catalogue ABFG, and work with its folded value
$\theta_{\rm nom}$. Near face-on, measurement noise can shift the
nominal inclination well away from the true value. We also compute
the measured amplitude signal $S$ from
Equation~\eqref{eq:ch4_amplitude_signals}, using $a_{0,\rm obs}$
from the catalogue ABFG and the four standard errors from the
published covariance. The median $S$ is 10.51, and
the 25th and 75th percentiles are 6.21 and 16.74. The interval
$5\leq S\leq20$ contains 85,191 sources, or 64.17\% of the sample.
We used the same interval for the mock test in
Section~\ref{subsec:ch4_individual_population}.

\begin{figure}[!htbp]
  \centering
  \includegraphics[width=0.88\linewidth]{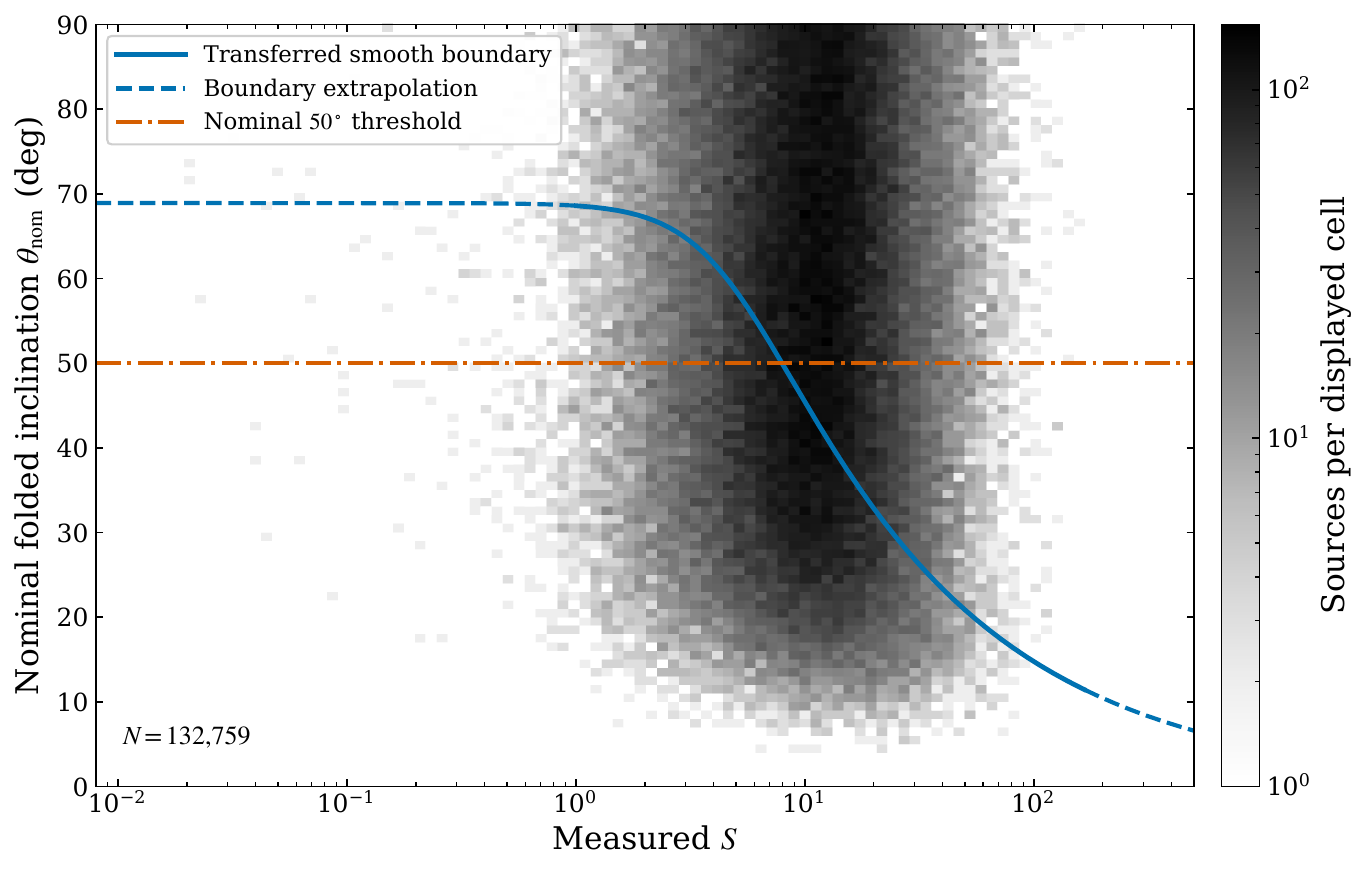}
  \caption{The 132,759 Gaia sources in observed amplitude signal and
  nominal folded inclination. The colour gives the number of sources
  in each cell, and $N$ is the total number of sources. The fixed $50^\circ$ threshold and
  signal-dependent curve select U below the threshold and MC
  at or above it. Nominal inclinations come directly from the
  published ABFG. The curve is solid over $1\leq S\leq166.81$,
  the range of injected signals used to fit it. Dashed portions
  show the extrapolations.}
  \label{fig:ch5_signal_nominal}
\end{figure}

Figure~\ref{fig:ch5_signal_nominal} shows two ways of choosing
between MC and U. The fixed threshold uses U if
$\theta_{\rm nom}<50^\circ$ and MC otherwise. This cut extends
beyond the near-face-on region so that U can also be applied when
noise shifts a nearly face-on orbit to a larger nominal inclination.

The \emph{Smooth-boundary switch} uses the measured amplitude
signal-to-noise ratio $S$ and the nominal folded inclination
$\theta_{\rm nom}=\min(i_{\rm nom},180^\circ-i_{\rm nom})$.
It selects U if $\theta_{\rm nom}<\theta_b(S)$ and covariance MC
otherwise, with the boundary
\begin{equation}
  \theta_b(S)=
  \frac{68.9207^\circ}
       {\left[1+(S/4.59059)^{2.46328}\right]^{1/4.92656}}.
  \label{eq:ch5_switch_boundary}
\end{equation}
We fit this curve to six mock crossovers where the two methods give
the same mean absolute error for their medians
(Appendix~\ref{subsec:app_crossover}). These crossovers
are measured in $\theta_{\rm true}$ at injected signals from 1
to 166.81. The threshold is higher at low signal and moves closer
to face-on as the signal increases. For DR3, we evaluate the curve
at the measured $S$ and compare it with $\theta_{\rm nom}$ to see
how transferring this trend affects the catalogue summaries.

Each rule keeps one complete distribution per source. The fixed
cut selects U for 56,457 sources (42.53\%), and the curve selects
U for 48,286 (36.37\%). Compared with the fixed cut, the curve
moves 6,228 mostly lower-signal sources from MC to U and 14,399
from U to MC. In the catalogue, 1,533 sources have $S<1$
and 17 have $S>166.81$, where we extrapolate the curve. Setting
their measured signals to the nearest endpoint of the mock fitting
range changes only six assignments and leaves the aggregate
distributions nearly unchanged (Appendix~\ref{subsec:app_recovery_bins}).
\FloatBarrier

\subsection{Median summaries and complete distribution stacks}
\label{subsec:ch5_distributions}

\begin{figure}[!htbp]
  \centering
  \includegraphics[width=0.96\linewidth]{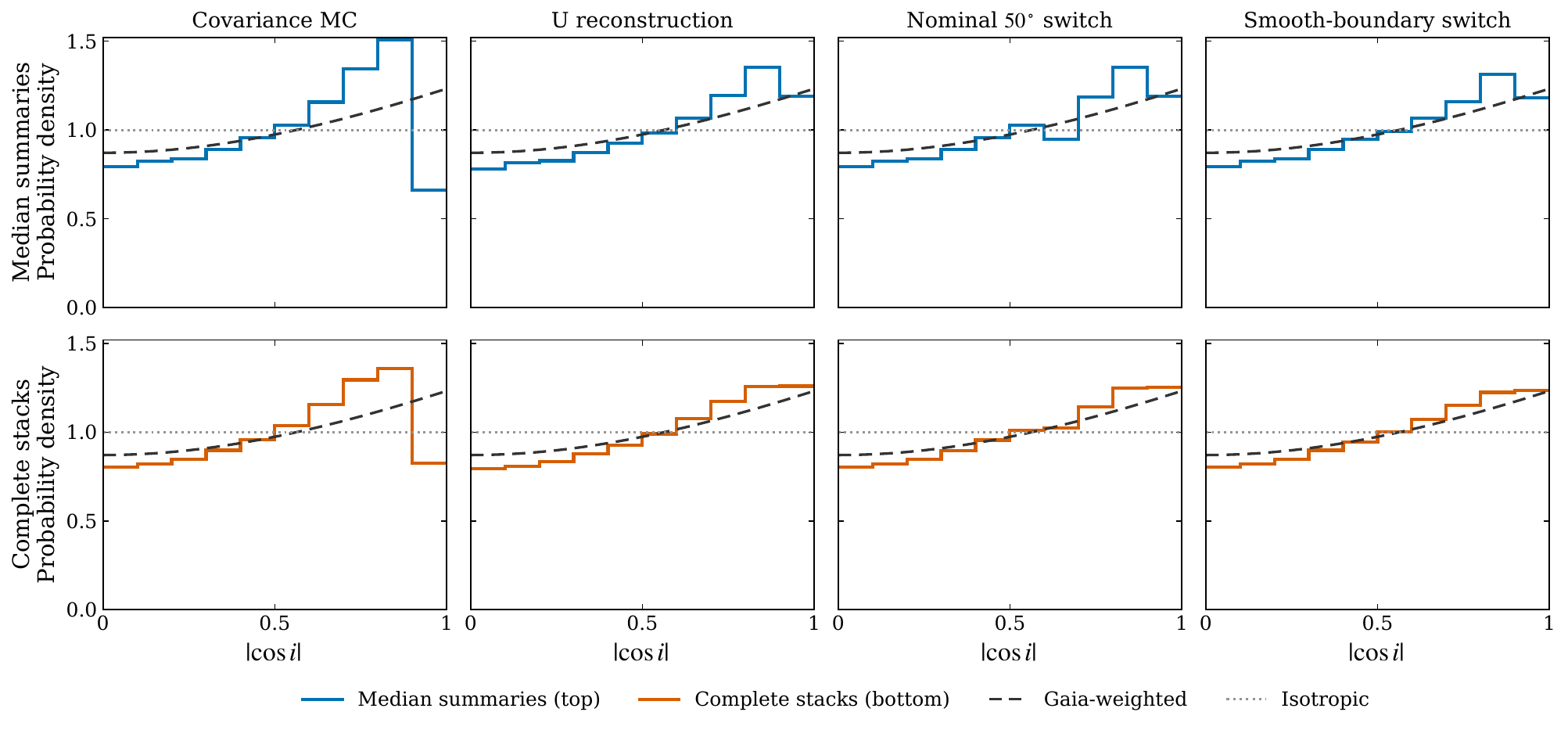}
  \caption{Four reconstructions of the common Gaia DR3 sample. Columns
  show all-MC, all-U, the nominal-$50^\circ$ rule, and the
  Smooth-boundary switch. The upper row assigns each source to
  its median bin; the lower row stacks its complete normalized
  distribution over the retained bins. All panels share the
  $|\cos i|$ bins and density normalization. The dotted line gives
  the isotropic reference. The dashed line gives the reference
  after applying an idealized Gaia sensitivity weighting.
  Each switching rule retains one complete reconstruction per
  source.}
  \label{fig:ch5_four_methods}
\end{figure}

Figure~\ref{fig:ch5_four_methods} compares all-MC, all-U, and the
two switching rules. The full distribution for each source comes
from the normalized U profile likelihood or from the MC draws.
We use the same ten equal-width bins in $u=|\cos i|=\cos\theta$
for all summaries. The median histogram counts each source once,
in the bin containing its median. The stack adds the weight each
source places in each bin. We store the weight for $\theta<20^\circ$
separately, so the regional counts and weights use the exact
threshold.

\FloatBarrier

The median histogram for MC falls steeply towards face-on
($u=1$). The MC stack retains more weight there, but it still
falls below the two reference distributions near the endpoint.
Using U increases the face-on contribution in both the median
histogram and the stack, as it does in the intermediate-signal
mock.

The Gaia-weighted curve in Figure~\ref{fig:ch5_four_methods}
illustrates the distribution expected for an intrinsically isotropic
binary population if detection efficiency scales with the root-mean-square
along-scan orbital signal. We use the circular-orbit approximation
of \citet[Section~3.2 and Appendix~C]{arenou2023gaia}, for which
that signal is proportional to $\sqrt{1+u^2}$. The isotropic and
Gaia-weighted references place 6.03\% and 7.32\%, respectively,
in the region $\theta<20^\circ$. The weighted curve is a model
prediction under these assumptions. Inferring the underlying
face-on fraction from DR3 would require modelling the full
selection of astrometric orbital solutions
\citep{halbwachs2023gaia}.

\begin{table}[htbp]
  \centering
  \caption{Reconstructed face-on weight in the Gaia DR3 sample.}
  \label{tab:ch5_faceon}
  \begin{tabular}{l r r r r}
    \toprule
    Reconstruction &
    \multicolumn{2}{c}{Median summary} &
    \multicolumn{2}{c}{Distribution stack}\\
    & Count & Fraction (\%) & Effective count & Fraction (\%)\\
    \midrule
    MC for all sources       & 2,557 & 1.926 & 4,746.9 & 3.576\\
    U for all sources        & 6,896 & 5.194 & 9,981.1 & 7.518\\
    Nominal-$50^\circ$ rule & 6,896 & 5.194 & 9,941.9 & 7.489\\
    Smooth-boundary switch   & 6,883 & 5.185 & 9,829.2 & 7.404\\
    \bottomrule
  \end{tabular}
  \tablecomments{All rows use
  132,759 sources and the region $\theta<20^\circ$. Saved cumulative
  weights at this exact threshold determine median membership.
  The effective count is the sum of the sources' weights within
  the region.}
\end{table}

In Table~\ref{tab:ch5_faceon}, MC gives 2,557 medians with
$\theta_{\rm med}<20^\circ$ and U gives 6,896. The fraction rises
from 1.93\% to 5.19\%. The stack gains 3.94 percentage points of
face-on weight, from 3.58\% with MC to 7.52\% with U. Both switching
rules give stacks close to all-U even though they use U for fewer
than half of the sources.

For the DR3 sources, U shifts many inferred inclinations towards
face-on. Its effect is more apparent in the full stack, where
51.5\% of the face-on weight comes from sources whose U medians
lie outside the region. A single median can therefore miss a
near-face-on orientation even with U, as the mock with known
inclinations demonstrates in Section~\ref{subsec:ch4_individual_population}.

For the DR3 sample we recommend the Smooth-boundary switch in
Equation~\eqref{eq:ch5_switch_boundary}. At the measured amplitude
signal-to-noise ratio $S$, use U if the nominal folded inclination is
below the boundary and covariance MC otherwise. Keep the complete
inclination distribution selected for each source. The rule selects U
for 36.37\% of the sample and raises the stacked weight within
$20^\circ$ of either pole from 3.58\% with MC alone to 7.40\%.

% ===== End sections/section5 =====
% ===== sections/section6 =====

\section{Discussion and conclusions}
\label{sec:discussion_conclusions}

A binary can admit a nearly face-on orbit even when its median
inclination lies well away from either pole. In the controlled mock at
$S_{\rm inj}=7.74$, every median lay outside the near-face-on region,
yet the orientation reconstruction assigned 7.43\% of the stacked
weight to that region, close to the injected fraction of 7.28\%.
For the DR3 catalogue we recommend using the measured amplitude
signal-to-noise ratio and nominal folded inclination to select a
distribution for each binary with the Smooth-boundary switch
(Equation~\eqref{eq:ch5_switch_boundary}). In this sample the switch
raises the stacked weight within $20^\circ$ of either pole from
3.58\% to 7.40\%, mitigating the apparent face-on deficit. Inferring
the fraction in the underlying binary population would also require
modelling the catalogue selection function.

For nominally near-face-on sources in Gaia DR4, we recommend sampling
the two orientation degrees of freedom directly. Among orbits of
comparable size, only a small fraction of the four-dimensional
Thiele--Innes coefficient space maps to near-face-on inclinations.
Drawing all four coefficients can therefore yield few near-face-on
trials even when a pole fits the data well. One can sample the
inclination and node on the orientation sphere and optimize the
photocentre semimajor axis and argument of periastron at each trial
direction. The fit at an exact pole can be evaluated explicitly.

Epoch astrometry can then test the weak signature of a tilt in the
individual along-scan displacements. Changing $a_0$ rescales the
whole orbit, whereas a small tilt foreshortens its projection in one
direction. For a circular orbit, the difference between the projected
semiaxes is only $a_0(1-|\cos i|)$. A joint fit to measurements at
different scan angles and orbital phases can test whether this
distortion remains detectable as the other orbital and astrometric
parameters vary. Where the combined scans resolve it, they can
constrain $a_0$ and $i$ separately. Otherwise the fit can still show
which near-face-on inclinations the data allow.

The Gaia DR3 and mock catalogues and the code used to reconstruct
inclinations and fit the switching boundary are available on
\href{https://github.com/Yiyang-Guo/the-Face-on-Deficit-of-Gaia-Astrometric-Binaries/tree/1ea68738a683a2fddceb66eee3f93993c6496381}{GitHub (commit \texttt{1ea6873})}.
% ===== End sections/section6 =====

% ===== sections/acknowledgments =====
\begin{acknowledgments}

The first author used OpenAI's ChatGPT to help edit and organize the manuscript, draft portions of the text, and check steps in the derivations. The author developed the scientific ideas, checked the calculations and physical interpretation, and made the final decisions on the manuscript, taking responsibility for its content.
This work is supported by the National Key R\&D Program of China (grant Nos. 2024YFC2207700 and 2024YFA1611801), by National Natural Science Foundation of China (NSFC, grant No. 12473066), and by the Shanghai Jiao Tong University 2030 Initiative.
This work is also supported by the Fundamental Research Funds for the Central Universities, by the 111 Project (No.~B20019), and by the Office of Science and Technology of the Shanghai Municipal Government (grant Nos.~24DX1400100 and ZJ2023-ZD-001).
\end{acknowledgments}
% ===== End sections/acknowledgments =====

\FloatBarrier
\appendix
% Distinct PDF anchors and per-appendix equation numbering.
\numberwithin{equation}{section}
\renewcommand{\theequation}{\Alph{section}\arabic{equation}}
\renewcommand{\theHequation}{appendix.\Alph{section}.\arabic{equation}}

% ===== appendices/appendix_a_mock_sampling =====

\section{Sampling details for the controlled GOST mock}
\label{app:ch3_mock_sampling}

This appendix gives the sampling details for the mock in
Section~\ref{subsec:ch3_mock_construction}.

\subsection{Scan sequences and orbital parameters}

We visit the equal-area cells of the Hierarchical Equal Area
isoLatitude Pixelization (HEALPix) in the GOST archive in random
order. We use resolution $N_{\rm side}=64$, where $N_{\rm side}$ is
the number of subdivisions along a side of a base pixel, and retain 5,000 distinct cells
that satisfy the requirements below. We express scan times as Julian
dates in Barycentric Coordinate Time, JD(TCB). For each cell we select
scans in $[2456891.5,2457902.0]$, remove exact duplicate records,
and adopt JD(TCB) $2457389.0$ as the reference epoch. We draw a
retention probability uniformly from $[0.65,0.95]$ for each cell and
retain each scan independently with that probability.

We draw the orbital period $P$ uniformly in $\log P$ between $10$ and
$10^4$ days, the eccentricity $e$ uniformly in $[0,0.95]$, and the
mean anomaly at the reference epoch uniformly in $[0,2\pi)$. A retained
scan sequence and one draw of these three orbital parameters define a
mock environment. The five basic astrometric parameters contribute
only a fixed term to the along-scan model. Once this term is subtracted,
generating the ABFG measurements requires no separate draws for those
parameters.

We retain environments with at least four scans and a numerically
full-column-rank design matrix. We compute the covariance in
Equation~\eqref{eq:ch2_ti_linear_response} by singular-value
decomposition of the weighted design matrix $N_{\rm AL}^{-1/2}D$.
All injected orientations and orbital sizes in an environment share
the same covariance.

\subsection{Injected orientations, signal levels, and noise}
\label{subsec:app_mock_signals}

We draw ten orientations per environment. We draw $\cos i$ from a
continuous distribution on $[-1,1]$ with density proportional to
$\sqrt{1+\cos^2 i}$, giving more weight to near-face-on orientations
than an isotropic distribution. We draw the node angle $\Omega$
uniformly in $[0,\pi)$ and the argument of periastron $\omega$
uniformly in $[0,2\pi)$, independently.

For each orientation, we use ten values of the injected
amplitude signal $S_{\rm inj}$, spaced uniformly in $\log S_{\rm inj}$
from $1$ to $10^4$. We use Equation~\eqref{eq:ch4_amplitude_signals}
with $C=C_{{\rm TI},{\rm fix}}$. At each signal this sets the
injected angular semimajor axis $a_{0,\rm inj}$. Together with
the injected $i$, $\Omega$, and $\omega$, this gives the true ABFG
vector through Equation~\eqref{eq:ch2_projection_matrix}.

For each orientation in each environment, we draw two independent
Gaussian error vectors with covariance $C_{{\rm TI},{\rm fix}}$.
We reuse each error vector across the ten signal levels and add it to
the corresponding true ABFG vectors as in
Equation~\eqref{eq:ch3_mock_measurement}. This pairing lets us compare
reconstruction at different signal levels for the same noise
realization.

The resulting sample contains
$5{,}000\times10\times10\times2=10^6$ noisy ABFG measurements.
We assign whole environments to the development, validation, and test
sets in proportions of $60\%$, $20\%$, and $20\%$. To estimate
uncertainty in population summaries, we also resample whole
environments, preserving the shared covariance within each environment
and the pairing across signal levels.

% ===== appendices/appendix_b_implementation =====
\section{Implementation of the U-space profile reconstruction}
\label{app:ch3_sampling}

This appendix gives the orbit fit used in
Section~\ref{subsec:ch3_profile_reconstruction} and the sampling
and weighting calculations used in Section~\ref{subsec:ch3_sampling_mc}.

\subsection{Joint optimization of amplitude and periastron direction}
\label{subsec:app_u_profile}

Once $i$ and $\Omega=\phi/2$ are fixed, the projection of the
orbital plane onto the sky is fixed. We describe the angular
semimajor axis by its two components in that plane,
$\boldsymbol b=(a_0\cos\omega,a_0\sin\omega)^{\mathsf T}$,
along and perpendicular to the line of nodes.
At fixed orientation, the $4\times2$ matrix $T(i,\Omega)$ maps these
two components to ABFG. Equation~\eqref{eq:ch2_projection_matrix}
gives one column for each component,
\begin{equation}
  \boldsymbol\beta=T(i,\Omega)\boldsymbol b,
  \qquad
  T(i,\Omega)=
  \begin{pmatrix}
     \cos\Omega&-\cos i\sin\Omega\\
     \sin\Omega& \cos i\cos\Omega\\
    -\cos i\sin\Omega&-\cos\Omega\\
     \cos i\cos\Omega&-\sin\Omega
  \end{pmatrix}.
  \label{eq:ch3_linear_nuisance}
\end{equation}
Changing the length of $\boldsymbol b$ changes the size of the
orbit, and turning it changes the direction of periastron.
Every pair of components gives an allowed size and direction
because $a_0\geq0$ and $\omega$ can take a full turn. We therefore
denote the fitted component vector by $\boldsymbol b_\star$ and
find it by weighted least squares,
\begin{equation}
  \boldsymbol b_\star
   =(T^{\mathsf T}C^{-1}T)^{-1}
     T^{\mathsf T}C^{-1}\boldsymbol\beta_{\rm obs}.
  \label{eq:ch3_linear_solution}
\end{equation}
Writing $b_{\star,1}$ and $b_{\star,2}$ for the two entries of
$\boldsymbol b_\star$, the fitted length is $a_{0,\star}=\sqrt{b_{\star,1}^2+b_{\star,2}^2}$.
For nonzero length, the fitted argument of periastron is
$\omega_\star=\operatorname{atan2}(b_{\star,2},b_{\star,1})$.
Here $\operatorname{atan2}(y,x)$ is the polar angle of a point with
Cartesian coordinates $(x,y)$. At zero length all periastron directions
give the same fit.
The remaining ABFG residual gives the score in
Equation~\eqref{eq:ch3_joint_profile}, with best-fit coefficients
$\boldsymbol\beta^\star=T\boldsymbol b_\star$. We compute the
fit by applying the inverse Cholesky factor of $C$ to the
measured coefficients and the columns of $T$. In the resulting
coordinates, the errors are uncorrelated and have unit variance.

\subsection{Local coordinates and the complete proposal density}
\label{subsec:app_u_proposal}

We form two complex combinations of the Thiele--Innes
coefficients, using $\mathrm{i}$ for the imaginary unit,
\begin{equation}
  \begin{aligned}
    z_\pm &= (A\pm G)+\mathrm{i}(B\mp F) \\
          &= a_0(1\pm\cos i)\exp[\mathrm{i}(\Omega\pm\omega)].
  \end{aligned}
  \label{eq:ch3_complex_modes}
\end{equation}
The second line follows from Equation~\eqref{eq:ch2_projection_matrix}. Near a pole the
larger term describes most of the projected motion, while the
smaller term carries the change in shape due to tilt. Their
ratio helps us place more trial directions near the orientation
suggested by the measurements. Let $z_{\pm,\rm obs}$ denote
these combinations evaluated at $\boldsymbol\beta_{\rm obs}$.
We set $s=+1$ if $|z_{+,\rm obs}|\geq|z_{-,\rm obs}|$ and
$s=-1$ otherwise. This puts the larger measured term in the
denominator of the complex shape coordinate $\zeta_s$. Its real
and imaginary parts are $e_1$ and $e_2$, respectively,
\begin{equation}
  \zeta_s=e_1+\mathrm{i}e_2
  =\begin{cases}
     z_-/\overline{z_+},&s=+1,\\
     z_+/\overline{z_-},&s=-1,
   \end{cases}
  \label{eq:ch3_shape_chart}
\end{equation}
where the overbar denotes complex conjugation.
In the ratio, $a_0$ cancels and the phases add to $\phi=2\Omega$,
leaving the following mapping to the U sphere,
\begin{equation}
  r\equiv|\zeta_s|=\frac{1-s\cos i}{1+s\cos i},
  \qquad
  \cos i=s\frac{1-r}{1+r},
  \qquad
  \phi=\operatorname{atan2}(e_2,e_1)\pmod{2\pi}.
  \label{eq:ch3_shape_inverse}
\end{equation}
The radius $r$ measures the relative size of the two ABFG terms.
It is zero at the pole selected by $s$ and one for an edge-on
orbit. The origin represents the pole for every azimuth. We keep
the same coordinates when drawing proposals, so $r>1$ is allowed
and maps to the other hemisphere.

Errors in ABFG change both the radius and the azimuth of the
measured point. We approximate how those errors spread the
point in $(e_1,e_2)$ by linearizing the ratio at the measured
coefficients. Let $J_e$ be the Jacobian of the two coordinates with
respect to ABFG there, and $C_e$ their resulting $2\times2$ covariance,
\begin{equation}
  C_e=J_e C J_e^{\mathsf T},
  \qquad
  J_e=\left.
    \frac{\partial(e_1,e_2)}{\partial(A,B,F,G)}
    \right|_{\boldsymbol\beta_{\rm obs}},
  \label{eq:ch3_local_proposal}
\end{equation}
where $\boldsymbol e_{\rm obs}=(e_{1,\rm obs},e_{2,\rm obs})^{\mathsf T}$
is the point obtained from $\boldsymbol\beta_{\rm obs}$. We draw from
the bivariate Gaussian density $g_s$ with mean $\boldsymbol e_{\rm obs}$
and covariance $C_e$ to sample its neighbourhood. A patch of a given area in this plane can cover
different solid angles at different radii. The corresponding
local proposal density per unit solid angle, $q_e$, is
\begin{equation}
  q_e(i,\phi)
    =g_s(r\cos\phi,r\sin\phi)\,
      \frac{r(1+r)^2}{2}.
  \label{eq:ch3_local_density}
\end{equation}
The factor is $r\,|dr/d(\cos i)|$. The $r$ comes from writing
plane area in polar coordinates, and the derivative converts
radial intervals into intervals in $\cos i$. We use this
factor to count draws per unit area on the sphere.

We also draw uniformly on the sphere so that every part of it
can be sampled. With uniform fraction $f$, the total sampling
density is
\begin{equation}
  q_{\rm mix}(i,\phi)
    =\frac{f}{4\pi}+(1-f)q_e(i,\phi),
  \label{eq:ch3_mixture_density}
\end{equation}
Uniform draws are uniform in $\cos i$ on $[-1,1]$ and in $\phi$
on $[0,2\pi)$. We use $f=0.25$ by default and $f=1$ if the
ratio or its covariance cannot define a local Gaussian.
Equation~\eqref{eq:ch3_importance_weights} divides each
likelihood by the total sampling density. This corrects for
how often we try each direction. The constant equal-area
reference density cancels when the weights are normalized.

For covariance MC, the two mode amplitudes sum to $2a_0$ and
their difference is $2a_0\cos i$. We thus recover the inclination
of each ABFG draw from
\begin{equation}
  \cos i_k^{\rm MC}
    =\frac{|z_{+,k}^{\rm MC}|-|z_{-,k}^{\rm MC}|}
           {|z_{+,k}^{\rm MC}|+|z_{-,k}^{\rm MC}|}.
  \label{eq:ch3_mc_inclination}
\end{equation}
Here $z_{\pm,k}^{\rm MC}$ are computed from the ABFG draw
$\boldsymbol\beta_k^{\rm MC}$ in Equation~\eqref{eq:ch3_covariance_mc}.
All draws receive equal weight. A zero ABFG vector has no
defined orientation, and its probability under the continuous
Gaussian model is zero.

\subsection{Numerical precision and the mixture-fraction check}
\label{subsec:app_u_precision}

A large set of draws can still give a noisy estimate if a few
directions carry most of the weight. We monitor the effective
sample size (ESS), $\mathrm{ESS}=1/\sum_k w_k^2$, which equals the
number of draws when their weights are equal. We also check the
numerical precision of the face-on weight $W_F$. Its estimated
sampling variance is
$\sum_k w_k^2[\mathbf 1(\theta_k<20^\circ)-W_F]^2$, where
$\mathbf 1$ is one for a draw in the face-on region and zero
elsewhere. In the controlled mock we use $\mathrm{ESS}<1000$
or an estimated standard error above 0.006 for $W_F$ to flag
calculations that need a larger set of draws. These checks tell
us how much the weighted result can change if we repeat the
random draws for the same ABFG.

We also compared the default 25\%/75\% allocation with a
50\%/50\% split. This check used three earlier Gaia-weighted
mock settings, each with 10,000 sources and $10^6$ proposals per
source. The two runs used the same ABFG, profile likelihood,
and weighting formula, with independent random draws. The
largest change in the stacked face-on fraction was
$0.0005021$ percentage points. Across the 80 equal-width
$|\cos i|$ bins, the largest difference in cumulative weight
at a saved boundary was $0.001215$ percentage points. These
differences measure the effect of changing the sampling
allocation on the tested population summaries.
% ===== End appendices/appendix_b_implementation =====
% ===== appendices/appendix_c_recovery =====
\section{Supplementary recovery and catalogue-comparison details}
\label{app:ch45_supplement}

\subsection{Absolute accuracy and face-on weights}

Table~\ref{tab:ch4_faceon_precision} shows how well the medians
recover the tilt of orbits with true inclinations near face-on. At each
signal we use the same 7,282 measurements with injected
$\theta<20^\circ$, two noise realizations for each of 3,641
orientations. We report the mean absolute error of the median
estimate and the fraction $P_{10}$ for which that estimate
is within $10^\circ$ of the injected angle. An estimate can be
within $10^\circ$ of the true angle even when its median falls
outside the face-on region.

\begin{table}[htbp]
  \centering
  \caption{Median accuracy for measurements with true
  $\theta<20^\circ$.}
  \label{tab:ch4_faceon_precision}
  \begin{tabular}{r r r r r}
    \toprule
    $S_{\rm inj}$ & MAE$_{\rm MC}$ & MAE$_U$ &
        $P_{10,\rm MC}$ & $P_{10,U}$\\
     & (deg) & (deg) & (\%) & (\%)\\
    \midrule
    1.00   & 63.42 & 46.37 & 0.00 & 0.00\\
    2.78   & 56.49 & 40.98 & 0.00 & 0.00\\
    7.74   & 36.64 & 25.24 & 0.00 & 0.15\\
    21.54  & 18.29 & 11.68 & 6.81 & 44.88\\
    59.95  & 7.17  & 4.89  & 74.02 & 89.49\\
    166.81 & 2.72  & 2.36  & 98.94 & 99.56\\
    $10^4$ & 0.052 & 0.051 & 100.00 & 100.00\\
    \bottomrule
  \end{tabular}
  \tablecomments{Each row uses
  7,282 measurements with true $\theta<20^\circ$. MAE denotes
  the mean absolute error of median estimates, and $P_{10}$ is the percentage
  within $10^\circ$ of the injected angle. Subscripts identify the reconstruction
  method. Intermediate signals above
  166.81 are omitted for compactness.}
\end{table}

\begin{figure}[!htbp]
  \centering
  \includegraphics[width=0.90\linewidth]{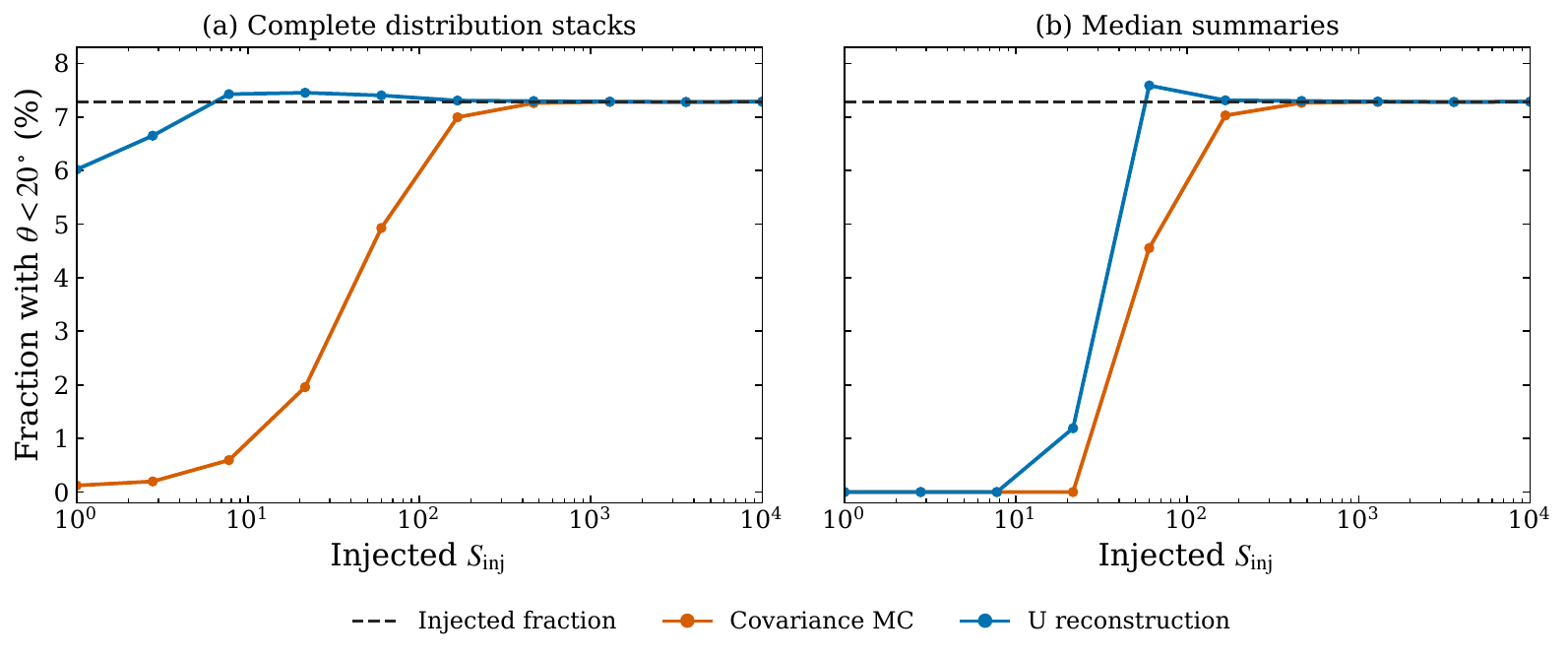}
  \caption{Recovered face-on fraction versus injected amplitude signal.
  Stacks sum regional weights, while median summaries count
  estimates inside $\theta<20^\circ$. The horizontal line is
  the empirical injected fraction, 7.282\%. Each signal uses
  100,000 noisy measurements from the same 50,000 orientations.
  The curves summarize this paired controlled experiment.}
  \label{fig:app_faceon_signal}
\end{figure}

\begin{figure}[!htbp]
  \centering
  \includegraphics[width=0.90\linewidth]{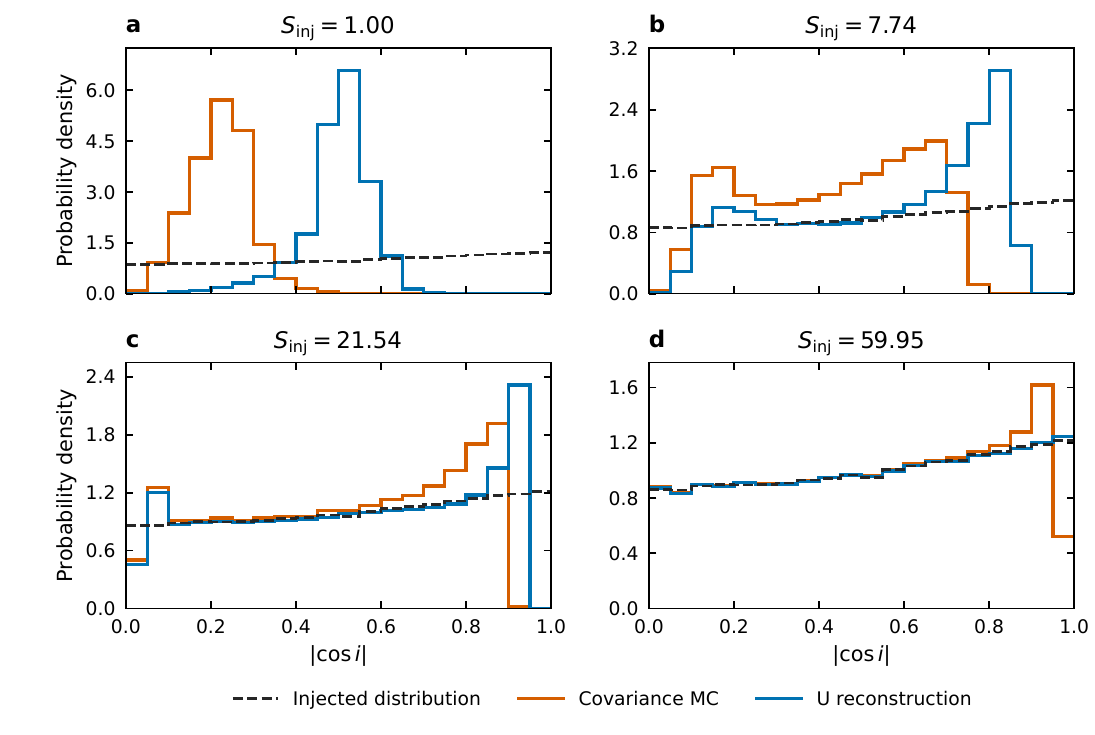}
  \caption{Histograms of the reconstructed inclination medians
  compared with the injected distribution at the four signals in
  Figure~\ref{fig:ch4_four_signals}. Each measurement contributes
  one median per method. Both figures use the same 20 equal-width
  bins in $u=|\cos i|$. The vertical range varies across panels.}
  \label{fig:app_four_medians}
\end{figure}

Figure~\ref{fig:app_faceon_signal} shows how much of the simulated
population each method places near face-on. We use all 100,000
measurements at each signal level and compare the fraction of
medians within $20^\circ$ with the fraction of the stacked
weight there. The horizontal line shows the fraction in the
injections used in these runs. Figure~\ref{fig:app_four_medians}
shows where the medians fall at the four signals in
Figure~\ref{fig:ch4_four_signals}. In the weaker-signal panels,
the medians rarely fall within $20^\circ$ of a pole even when
the full distributions still carry weight there.

\FloatBarrier

\subsection{Estimating and approximating the median-error crossover}
\label{subsec:app_crossover}

The crossover marks the true folded inclination at which U and MC
have the same mean absolute error of the median. We compare the two
errors for each mock measurement in the development and validation
sets. At each injected signal, we sum these paired differences in
$1^\circ$ bins in $\theta_{\rm true}$. We smooth the sums and the bin
counts separately with a $2^\circ$ Gaussian kernel, then divide
to obtain the local mean difference. This gives each measurement
the same weight before smoothing.

Starting with the bin centred at $2.5^\circ$, we find the first
pair of adjacent bins where the mean difference changes from
positive to zero or negative. We interpolate between their
centres to find the crossing. The black curve in
Figure~\ref{fig:ch4_mechanism} joins the first six crossings by
shape-preserving interpolation in log signal. The error bars
give the 2.5th and 97.5th percentiles of the crossing angle at
each signal, using 300 resamples of whole scan environments and
the same smoothing. This keeps measurements with shared covariance
or noise together. The bars describe the precision of each mock
crossing under this procedure. The development and validation
sets come from the same previously inspected mock.

For the Smooth-boundary switch we fit the function in
Equation~\eqref{eq:ch5_switch_boundary} to the same six crossings.
The six crossings span $S_{\rm inj}$ from 1 to 166.81 and receive
equal weight
in the fit. The formula differs from the six mock crossing angles
by $0.33^\circ$ root mean square and $0.62^\circ$ at most. These
differences describe how closely the formula follows the
crossings. The rule in Section~\ref{subsec:ch5_selection} evaluates
the formula at the measured $S$ and compares
the resulting threshold with $\theta_{\rm nom}$.

\subsection{Inclination bins and regional weights}
\label{subsec:app_recovery_bins}

The mock plots in Figures~\ref{fig:ch4_four_signals}
and~\ref{fig:app_four_medians} use 20 bins of width 0.05 in
$u=|\cos i|$, from 0 to 1. For the stacks, we regenerate the
original draws with their recorded seeds and sample counts,
then sum their weights in each bin and average over measurements.
For the median histograms, we assign each measurement to the bin
containing $\cos\theta_{\rm med}$. We bin the injected inclinations
in the same way and divide the resulting bin probabilities by
0.05 to plot densities.

We compare each cumulative stack with the cumulative injected
distribution at the equal-width bin boundaries. The maximum
absolute difference gives the gaps in
Table~\ref{tab:app_cumulative_discrepancies}. The measured-signal
comparison in Section~\ref{subsec:ch4_individual_population}
uses these same boundaries and the injections for the selected
test measurements. The exact face-on threshold,
$u=\cos20^\circ$, falls inside a bin. We calculate $W_F$ directly
from the draws at that threshold.

\begin{table}[htbp]
  \centering
  \caption{Largest absolute cumulative difference between
  each stack and the injected population.}
  \label{tab:app_cumulative_discrepancies}
  \begin{tabular}{r r r}
    \toprule
    $S_{\rm inj}$ & MC & U\\
     & (percentage points) & (percentage points)\\
    \midrule
    7.74  & 18.01 & 3.19\\
    21.54 & 6.74  & 0.54\\
    59.95 & 2.50  & 0.15\\
    \bottomrule
  \end{tabular}
  \tablecomments{Cumulative weights are compared at the
  boundaries of the 20 equal-width bins in $u=|\cos i|$.}
\end{table}

For each catalogue source we save ten equal-width $|\cos i|$
bins and cumulative weights at selected angular thresholds.
The median histogram records the bin that contains the median.
The $20^\circ$ threshold lies inside the final $|\cos i|$ bin,
which extends to about $25.8^\circ$ from the pole. We save the
weight within $20^\circ$ directly. That weight tells us both how
much the source contributes to the face-on stack and whether
its median falls in the face-on region. Both reconstructions
use 65,536 draws per catalogue source.

We check the effect of using the crossover formula outside the
fitted signal range by setting those signals to the nearest
endpoint. This changes the method selected for six sources.
The largest change in the stacked cumulative weight at any
saved boundary is $1.17\times10^{-5}$, or 0.00117 percentage
points.

% ===== End appendices/appendix_c_recovery =====

% Keep pending appendix figures before the reference list.
\clearpage
\bibliographystyle{aasjournalv7}
\bibliography{ref}

\begin{thebibliography}{}
\expandafter\ifx\csname natexlab\endcsname\relax\def\natexlab#1{#1}\fi
\providecommand{\url}[1]{\href{#1}{#1}}
\providecommand{\dodoi}[1]{doi:~\href{http://doi.org/#1}{\nolinkurl{#1}}}
\providecommand{\doeprint}[1]{\href{http://ascl.net/#1}{\nolinkurl{http://ascl.net/#1}}}
\providecommand{\doarXiv}[1]{\href{https://arxiv.org/abs/#1}{\nolinkurl{https://arxiv.org/abs/#1}}}

% type= article
\bibitem[{F. Arenou {et~al.}(2023)Arenou, Babusiaux, Barstow, Faigler,
  Jorissen, Kervella, Mazeh, Mowlavi, Panuzzo, Sahlmann,
  {et~al.}}]{arenou2023gaia}
Arenou, F., Babusiaux, C., Barstow, M.~A., {et~al.} 2023, \bibinfo{title}{Gaia
  Data Release 3-Stellar multiplicity, a teaser for the hidden treasure,}
  Astronomy \& astrophysics, 674, A34

% type= article
\bibitem[{K. Cui {et~al.}(2026)Cui, Xiao, Feng, Liu, Nayakshin, Hall, Guo, Lai,
  Ogihara, Rui, Boss, Butler, \& Xuan}]{cui2026desert}
Cui, K., Xiao, G.-Y., Feng, F., {et~al.} 2026, \bibinfo{title}{A universal
  brown dwarf desert formed between planets and stars,} Proceedings of the
  National Academy of Sciences, 123, e2524764123,
  \dodoi{10.1073/pnas.2524764123}

% type= article
\bibitem[{K. El-Badry {et~al.}(2024)El-Badry, Lam, Holl, Halbwachs, Rix, Mazeh,
  \& Shahaf}]{elbadry2024gaiamock}
El-Badry, K., Lam, C., Holl, B., {et~al.} 2024, \bibinfo{title}{A generative
  model for {Gaia} astrometric orbit catalogs: selection functions for binary
  stars, giant planets, and compact object companions,} The Open Journal of
  Astrophysics, 7, \dodoi{10.33232/001c.125461}

% type= article
\bibitem[{J.-L. Halbwachs {et~al.}(2023)Halbwachs, Pourbaix, Arenou, Galluccio,
  Guillout, Bauchet, Marchal, Sadowski, \& Teyssier}]{halbwachs2023gaia}
Halbwachs, J.-L., Pourbaix, D., Arenou, F., {et~al.} 2023, \bibinfo{title}{Gaia
  Data Release 3-Astrometric binary star processing,} Astronomy \&
  Astrophysics, 674, A9

% type= article
\bibitem[{F. Kiefer {et~al.}(2019)Kiefer, H{\'e}brard, Sahlmann, Sousa,
  Forveille, Santos, Mayor, Deleuil, Wilson, Dalal, D{\'i}az, Henry, Hagelberg,
  Hobson, Demangeon, Bourrier, Delfosse, Arnold, Astudillo-Defru, Beuzit,
  Boisse, Bonfils, Borgniet, Bouchy, Courcol, Ehrenreich, Hara, Lagrange,
  Lovis, Montagnier, Moutou, Pepe, Perrier, Rey, Santerne, S{\'e}gransan, Udry,
  \& Vidal-Madjar}]{kiefer2019sophie}
Kiefer, F., H{\'e}brard, G., Sahlmann, J., {et~al.} 2019,
  \bibinfo{title}{Detection and characterisation of 54 massive companions with
  the {SOPHIE} spectrograph. Seven new brown dwarfs and constraints on the
  brown dwarf desert,} Astronomy \& Astrophysics, 631, A125,
  \dodoi{10.1051/0004-6361/201935113}

% type= article
\bibitem[{V.~V. Makarov(2025)Makarov}]{makarov2025orbital}
Makarov, V.~V. 2025, \bibinfo{title}{Orbital inclination of astrometric
  binaries and the dearth of face-on orbits in Gaia DR3 solutions,} The
  Astrophysical Journal Letters, 981, L23, \dodoi{10.3847/2041-8213/adb840}

% type= article
\bibitem[{J. Sahlmann {et~al.}(2011)Sahlmann, Segransan, Queloz, Udry, Santos,
  Marmier, Mayor, Naef, Pepe, \& Zucker}]{sahlmann2011search}
Sahlmann, J., Segransan, D., Queloz, D., {et~al.} 2011, \bibinfo{title}{Search
  for brown-dwarf companions of stars,} Astronomy \& Astrophysics, 525, A95

\end{thebibliography}

\end{document}